\documentclass[%
 preprint,
 amsmath,amssymb,
 aps,
]{revtex4-2}
\usepackage{graphicx}
\usepackage{dcolumn}
\usepackage{bm}
\usepackage[margin=2.25cm]{geometry}
\usepackage{amsmath,amssymb,mathtools,bm,mathrsfs}
\usepackage{microtype}
\usepackage[hidelinks]{hyperref}
\allowdisplaybreaks[2]

\begin{document}


\title{Spin–Orbit Dynamics and Angular Momentum Transfer in Structured Media}
\author{Lili Yang$^1$}
\author{Longlong Feng$^1$}
\author{Pengming Zhang$^1$}
\affiliation{
 $^1$School of Physics and Astronomy, Sun Yat-Sen University, Zhuhai 519082, China}

\date{\today}

\begin{abstract}
We present a general description of optical angular momentum
dynamics in structured media using the optical Dirac equation,
encompassing both spin--orbit conversion and the torque exerted
by light on matter.
The equation of motion for the total angular momentum operator
is consistent with the Maxwell virtual-work principle.
An analysis of the Hamiltonian reveals that a mismatch between
the electric and magnetic responses couples the two helicity
sectors, opening additional channels for spin--orbit exchange.
In a superposition of three guided modes, tuning the phase of
one mode can create or annihilate a pair of exchange reversals
without changing the modal weights.
For azimuthally varying omega-type magnetoelectric coupling,
coherence between positive- and negative-frequency branches
can induce Zitterbewegung-like oscillations of the total
optical angular momentum.
\end{abstract}

\maketitle


\section{Introduction}
The mechanical effects of optical angular momentum (AM)
were established by Beth's measurement of the torque exerted
by circularly polarized light~\cite{beth1936}.
The identification of orbital angular momentum (OAM) in
optical vortex beams subsequently revealed an AM degree of
freedom associated with the spatial structure of light,
distinct from polarization-related spin angular momentum
(SAM)~\cite{allen1992,oneil2002,yao2011,padgett2017}.
Experiments on optically trapped particles have demonstrated
the mechanical transfer of both
contributions~\cite{friese1998,garces2003}.
Studies of structured fields and magnetoelectric particles
have further revealed force and torque mechanisms associated
with spatial field variations and the constitutive
response~\cite{nieto2015,bliokh2014mag,canaguier2013,xu2024}.

Understanding optical AM transfer requires a consistent
definition of electromagnetic momentum, from which the
orbital contribution to AM is constructed. In material
media, this raises the question of how total momentum is
partitioned between the electromagnetic field and matter.
The Abraham--Minkowski
debate~\cite{gordon1973,brevik1979,pfeifer2007,milonni2010}
addresses this issue through the kinetic and canonical
interpretations of Abraham and Minkowski momenta,
respectively~\cite{barnett2010,barnettloudon2015,Yang2026Minkowski}.
For structured electromagnetic fields, canonical momentum
is associated with spatial translations and phase gradients,
whereas the Poynting momentum characterizes energy flow.
Their distinction is particularly significant in evanescent
and dispersive
fields~\cite{bliokh2013photon,bliokh2014evan,bliokh2017prl,bliokh2017complex}.
The canonical formulation also permits a separation of optical
AM into SAM and
OAM~\cite{vanenk1994,bialynicki2011,barnett2010rotation,bliokh2014conserve},
with material contributions to the conservation laws
becoming important in dispersive
media~\cite{philbin2011,philbinallanson2012}.

This separation provides a basis for describing optical
spin--orbit interactions, through which AM is redistributed
between its spin and orbital components, as demonstrated
in focusing and scattering systems and in $q$-plates~
\cite{zhao2007,bliokh2010,bliokh2011focus,bliokh2015soi,PhysRevLett.96.163905,PhysRevLett.103.013601}. Spin--orbit interactions also manifest themselves in the
spin and orbital Hall effects of light, where geometric
phases and AM conservation govern spin- and orbital-dependent
transverse transport~\cite{Onoda2004Hall,bliokh2006,Bliokh2006GeometricalOO,HostenKwiat2008SpinHall,Bliokh2008GeometrodynamicsOS,yangfeng2025}.
Axial rotational symmetry permits compensating changes
in SAM and OAM while conserving total angular momentum
(TAM)~\cite{fernandez2012,bliokh2013dual}, whereas its
breaking allows TAM exchange between light and matter.
Electromagnetic duality symmetry provides an independent
constraint through helicity
conservation~\cite{fernandez2013,cameron2012helicity,cameron2012noether}. These two processes raise the question of how individual
constitutive couplings govern both internal AM conversion
and mechanical AM transfer.

The optical Dirac equation, derived directly from Maxwell's
equations, provides a Hamiltonian representation of
structured light~\cite{PhysRevA.106.043513}.
Our previous studies have employed this formulation to
investigate medium-induced Berry connections, optical
spin--orbit interactions, and the spin and orbital Hall
effects of
light~\cite{yangfeng2025,yang2026kramers,yang2025spinorbitcouplinghelicalwaveguides}.
By decomposing the constitutive response into scalar,
vector, and rank-2 tensor components, the optical Dirac
formulation identifies distinct coupling operators in the
Hamiltonian. Their individual contributions to optical AM
evolution and mechanical reaction torque thus become
explicit in the equations of motion.

In this work, we establish a unified Hamiltonian description
of optical AM dynamics and mechanical reaction torque in
linear, lossless, nondispersive media.
Rotational covariance of the optical Dirac Hamiltonian
connects the Heisenberg equation for TAM to the mechanical
torque derived independently from Maxwell virtual work.
For vanishing boundary AM flux, this equivalence establishes
an AM balance for each constitutive channel and identifies
the symmetry conditions governing internal SAM--OAM
conversion and AM exchange with the medium.

In Sec.~\ref{sec:material_torque_h}, we examine spin-degenerate
media and show that rank-1 and rank-2 constitutive textures
induce SAM--OAM conversion with a common angular-momentum
selection rule under axial rotational symmetry.
Section~\ref{sec:general_gamma5_torque} extends the analysis
to electric--magnetic constitutive mismatch, which introduces
$\gamma^5$-dependent interblock couplings.
We show that interference among positive-frequency eigenmodes
can repeatedly reverse the direction of SAM--OAM exchange
in an axially symmetric medium.
For three guided modes with the same TAM eigenvalue, changing
the phase of one mode at fixed modal weights controls both
the direction of exchange and the timing of its reversals.
In Sec.~\ref{sec:mat_magnetoelectric}, we investigate chiral
and omega-type magnetoelectric couplings, which exhibit
distinct helicity-coupling properties.
For omega-type coupling, coherence between positive- and
negative-frequency branches gives rise to Zitterbewegung (ZB)-like
oscillations of optical TAM and mechanical reaction torque
in mixed-frequency states.

\section{Optical Angular Momentum Dynamics and Mechanical Reaction Torque}
\label{sec:material_torque_h}
We use natural units, $c=\hbar=\varepsilon_0=\mu_0=1$. The physical time is denoted by $t$, while $\Theta$ denotes the rigid rotation angle of the material about the $z$ axis. Monochromatic complex fields follow the convention $\mathrm e^{-\mathrm i\omega t}$. We consider a lossless, nondispersive, linear medium with positive-definite constitutive tensors.
In the absence of free charges and currents, Maxwell's equations are
\begin{equation}
\partial_t\mathbf D=\nabla\times\mathbf H,\qquad
\partial_t\mathbf B=-\nabla\times\mathbf E,\qquad
\nabla\cdot\mathbf D=\nabla\cdot\mathbf B=0.
\label{eq:mat_maxwell}
\end{equation}
For a virtual rotation of the material, we keep $\mathbf D$ and $\mathbf B$ fixed. The instantaneous electromagnetic energy is
\begin{equation}
H_{\mathrm{EM}}[\mathbf D,\mathbf B;\Theta]
=\frac12\int_V\!\left[
\mathbf D\cdot\boldsymbol\varepsilon_\Theta^{-1}\mathbf D
+\mathbf B\cdot\boldsymbol\mu_\Theta^{-1}\mathbf B
\right]\mathrm d^3r.
\label{eq:mat_energy}
\end{equation}
The mechanical torque is the generalized force conjugate to $\Theta$, given by the negative derivative of the electromagnetic energy. For monochromatic fields, its cycle average is
\begin{equation}
\begin{aligned}
\langle\Gamma_z^{\mathrm{mat}}\rangle
&=-\left\langle
\left.\partial_\Theta H_{\mathrm{EM}}\right|_{\mathbf D,\mathbf B}
\right\rangle\\
&=-\frac14\int_V\!\left[
\mathbf D^*\cdot(\partial_\Theta\boldsymbol\varepsilon_\Theta^{-1})\mathbf D
+\mathbf B^*\cdot(\partial_\Theta\boldsymbol\mu_\Theta^{-1})\mathbf B
\right]\mathrm d^3r.
\end{aligned}
\label{eq:mat_virtual_work}
\end{equation}
The integration is performed over a fixed region $V$ in the laboratory frame, including the material texture and its interfaces. Their rigid rotation is described by the $\Theta$ dependence of the constitutive tensors. The connection between this virtual-work expression and the photon wave function is derived in Appendix~\ref{app:maxwell_six_to_four}. Mechanical radiation torque has been demonstrated through polarization transfer and investigated for dipolar particles and structured illumination~\cite{beth1936,nieto2015,xu2024}. These results motivate identifying the mechanical observable through the field--material energy and AM balance~\cite{gordon1973,barnettloudon2015,philbinallanson2012}.

\subsection{Angular Momentum Evolution in Optical Dirac Theory}

We consider a spin-degenerate medium characterized by $\boldsymbol\varepsilon=\boldsymbol\mu=\chi$. In the circular polarization basis, the inverse constitutive tensor of the unrotated medium takes the form
\begin{equation}
\Gamma_0=\chi_0^{-1}=
\begin{pmatrix}
Q_0&Q_{+2}&Q_{+1}\\
Q_{-2}&Q_0&Q_{-1}\\
Q_{-1}&Q_{+1}&q_0
\end{pmatrix},
\qquad
Q_{-n}=Q_{+n}^*
\quad(n=1,2).
\label{eq:single_constitutive}
\end{equation}
Here, $Q_0$ and $q_0$ denote the diagonal constitutive components, while $Q_{\pm1}$ and $Q_{\pm2}$ carry azimuthal weights one and two under rotations about the $z$ axis. In terms of the Cartesian components of the inverse constitutive tensor, these quantities are defined by $Q_0=(\Gamma_{xx}+\Gamma_{yy})/2$, $q_0=\Gamma_{zz}$, $Q_{\pm1}=(\Gamma_{xz}\mp\mathrm{i}\Gamma_{yz})/\sqrt{2}$, and $Q_{\pm2}=(\Gamma_{xx}-\Gamma_{yy}\mp2\mathrm{i}\Gamma_{xy})/2$. The rank-1 components form the transverse vector $\mathbf q=(Q_{+1},Q_{-1})^T$ in the circular basis\cite{PhysRevA.106.043513}.

\noindent\textit{Optical Dirac representation and axial rotations.}---
We choose the $z$ axis as the longitudinal propagation direction
and introduce the four-component photon wave
function~\cite{PhysRevA.106.043513,yangfeng2025}
\begin{equation}
\widetilde\Psi=
\begin{pmatrix}
\widetilde\Psi_+\\
\widetilde\Psi_-
\end{pmatrix},
\qquad
\widetilde\Psi_\pm
=\mathbf D_\perp\pm\mathrm i\sigma_3\mathbf B_\perp.
\label{eq:mat_spinor}
\end{equation}
For the unrotated medium, the wave function obeys the optical
Dirac equation
\begin{equation}
\mathrm i\partial_t\widetilde\Psi
=\hat{\mathcal H}_0\widetilde\Psi,
\qquad
\hat{\mathcal H}_0^\dagger\widetilde\beta
=\widetilde\beta\hat{\mathcal H}_0,
\label{eq:mat_G_H_relation}
\end{equation}
where $\widetilde\beta=\operatorname{diag}(I_2,-I_2)$. The second relation expresses the pseudo-Hermiticity of
the Hamiltonian~\cite{BENDER2005333,Ashida2020NonHermitianP,yangfeng2025,yang2026photons},
which is self-adjoint with respect to the indefinite inner
product
$\langle\psi_1,\psi_2\rangle_{\widetilde\beta}
=\langle\psi_1,\widetilde\beta\psi_2\rangle$.
This metric endows the optical Dirac system with a Krein-space
structure~\cite{LeinSato2019,Flynn2020NJP,Massarelli2022,yang2026bogoliubovdynamicszitterbewegungoptical}.

The Hamiltonian in Eq.~\eqref{eq:mat_G_H_relation} takes the explicit form
\begin{equation}
\hat{\mathcal H}_0=
\begin{pmatrix}
\hat m_1&0&0&\hat p_+\\
0&\hat m_2&\hat p_-&0\\
0&-\hat p_+&-\hat m_1&0\\
-\hat p_-&0&0&-\hat m_2
\end{pmatrix},
\qquad
\hat m_a=\hat m_a^\dagger,\quad
\hat p_-=\hat p_+^\dagger.
\label{eq:mat_h_matrix}
\end{equation}
General expressions for $\hat m_a$ and $\hat p_\pm$
are derived in Appendix~\ref{app:maxwell_six_to_four}.
For spatially uniform constitutive parameters,
$\hat m_1=\hat m_2=\hat m$, and these operators reduce to
\begin{equation}
\hat m=Q_0\hat{k}_z+\frac{q_0}{2k_z}\hat{\mathbf k}_\perp^2
-\mathbf q\cdot\hat{\mathbf k}_\perp,\qquad
\hat p_\pm=Q_{\pm2}\hat{k}_z-2Q_{\pm1}\hat k_\pm
+\frac{q_0}{k_z}\hat k_\pm^2.
\label{eq:mat_mp_compact}
\end{equation}
To relate the rotational dependence of the Hamiltonian
to optical AM, consider a rigid rotation of the material
about the $z$ axis by an angle $\Theta$. In the helicity
basis, the inverse constitutive tensor transforms as
\begin{equation}
\Gamma_\Theta(\mathbf r)
=R_z(\Theta)\Gamma_0(R_z^{-1}(\Theta)\mathbf r)R_z^\dagger(\Theta),
\label{eq:mat_rigid_chi}
\end{equation}
where $R_z(\Theta)=\operatorname{diag}
(\mathrm e^{-\mathrm i\Theta},\mathrm e^{\mathrm i\Theta},1)$
is the rotation matrix for the helical components.
The constitutive components entering the rotated
Hamiltonian $\hat{\mathcal H}_\Theta$ therefore satisfy
\begin{equation}
\begin{aligned}
Q_{\pm n,\Theta}(r,\phi)
&=\mathrm e^{\mp\mathrm i n\Theta}
Q_{\pm n,0}(r,\phi-\Theta),\\
\partial_\Theta Q_{\pm n,\Theta}
&=-(\partial_\phi\pm\mathrm i n)Q_{\pm n,\Theta},
\quad n=1,2.
\end{aligned}
\label{eq:mat_Q_rotation}
\end{equation}
The corresponding axial rotation of the photon wave
function is generated by the canonical TAM operator,
which combines orbital and spin
contributions~\cite{barnett2010rotation,bliokh2010,bialynicki2011,bliokh2014conserve}.
In the four-component optical Dirac representation,
this generator reads~\cite{yang2026photons}
\begin{equation}
\hat{\mathcal J}_z=\hat L_z^{\mathrm{can}}I_4+\hat{\mathcal S}_z,\qquad
\hat{\mathcal S}_z=\operatorname{diag}(\sigma_3,\sigma_3),\qquad
\hat L_z^{\mathrm{can}}=-\mathrm i\partial_\phi.
\label{eq:mat_J_original}
\end{equation}
Rotational covariance of Maxwell's equations thus relates
the Hamiltonians of the original and rotated media
through the wave-function rotation generated by
$\hat{\mathcal J}_z$,
\begin{equation}
\hat{\mathcal H}_\Theta=\hat{\mathcal V}_\Theta\hat{\mathcal H}_0\hat{\mathcal V}_\Theta^{-1},\qquad
\hat{\mathcal V}_\Theta=\mathrm e^{-\mathrm i\Theta\hat{\mathcal J}_z},\qquad
\partial_\Theta\hat{\mathcal H}_\Theta=\mathrm i[\hat{\mathcal H}_\Theta,\hat{\mathcal J}_z].
\label{eq:mat_rotation_covariance}
\end{equation}
The canonical optical TAM associated with this generator is
\begin{equation}
\widetilde{\mathcal{J} }_z=\frac1{8k_z}\int_V
\widetilde\Psi^\dagger\widetilde\beta\hat{\mathcal J}_z
\widetilde\Psi\,\mathrm d^3r.
\label{eq:mat_ph_J}
\end{equation}
For vanishing net AM flux through the boundary, the Heisenberg equation and rotational covariance give
\begin{equation}
\frac{\mathrm d\widetilde{\mathcal{J}}_z}{\mathrm dt}=\frac{\mathrm i}{8k_z}\int_V\widetilde\Psi^\dagger\widetilde\beta[\hat{\mathcal H}_\Theta,\hat{\mathcal J}_z]\widetilde\Psi\,\mathrm d^3r=\frac1{8k_z}\int_V\widetilde\Psi^\dagger\widetilde\beta(\partial_\Theta\hat{\mathcal H}_\Theta)\widetilde\Psi\,\mathrm d^3r=-\langle\Gamma_z^{\mathrm{mat}}\rangle.
\label{eq:mat_reaction_theorem}
\end{equation}
The last equality follows from the Maxwell virtual-work expression
in Eq.~\eqref{eq:mat_virtual_work} and its four-component
representation derived in Appendix~\ref{app:maxwell_six_to_four}.

\noindent\textit{Extension to an arbitrary rotation axis.}---
The axial AM balance extends to an arbitrary longitudinal
reference direction $\mathbf n$ by rotating the physical
system together with its four-component representation.
In Cartesian coordinates, let $R_0\in SO(3)$ satisfy
$R_0\mathbf e_z=\mathbf n$, where $\mathbf n$ is a unit vector.
A rotation through an angle $\alpha$ about this axis is given by
\begin{equation}
R_{\mathbf n}(\alpha)=R_0R_z(\alpha)R_0^{-1}.
\label{eq:mat_axis_rotation}
\end{equation}
The transverse projector associated with $\mathbf n$
defines the corresponding wave-vector and field components,
\begin{equation}
\mathsf P_{\mathbf n}=I_3-\mathbf n\mathbf n^T,\qquad
\hat k_\parallel^{(\mathbf n)}=\mathbf n\cdot\hat{\mathbf k},\qquad
\hat{\mathbf k}_\perp^{(\mathbf n)}=\mathsf P_{\mathbf n}\hat{\mathbf k},\qquad
(\mathbf D_\perp^{(\mathbf n)},\mathbf B_\perp^{(\mathbf n)})
=(\mathsf P_{\mathbf n}\mathbf D,\mathsf P_{\mathbf n}\mathbf B).
\label{eq:mat_axis_projection}
\end{equation}
Rotating the fields, circular polarization basis, wave
vectors, and constitutive texture
$\Gamma^{(\mathbf n)}(\mathbf r)=R_0\Gamma^{(z)}(R_0^{-1}\mathbf r)R_0^T$
induces a mapping $\hat{\mathcal W}_{R_0}$ between the two
representations. Under this mapping, the Hamiltonian and
TAM generator obey the covariance relations
\begin{equation}
\hat{\mathcal H}_{\mathbf n}^{(\alpha)}
=\hat{\mathcal W}_{R_0}\hat{\mathcal H}_{z}^{(\alpha)}\hat{\mathcal W}_{R_0}^{-1},\qquad
\hat{\mathcal J}_{\mathbf n}
=\hat{\mathcal W}_{R_0}\hat{\mathcal J}_z\hat{\mathcal W}_{R_0}^{-1},\qquad
\partial_\alpha\hat{\mathcal H}_{\mathbf n}^{(\alpha)}
=\mathrm i[\hat{\mathcal H}_{\mathbf n}^{(\alpha)},\hat{\mathcal J}_{\mathbf n}],
\label{eq:mat_axis_covariance}
\end{equation}
where $\hat{\mathcal H}_{z}^{(\alpha)}$ denotes the axial
Hamiltonian at $\Theta=\alpha$. In the circular polarization
basis adapted to $\mathbf n$, the TAM generator retains
its orbital and spin decomposition,
\begin{equation}
\hat{\mathcal J}_{\mathbf n}
=\hat L_{\mathbf n}^{\mathrm{can}}I_4+\hat{\mathcal S}_{\mathbf n},\qquad
\hat L_{\mathbf n}^{\mathrm{can}}
=-\mathrm i(\mathbf n\times\mathbf r)\cdot\nabla,\qquad
\hat{\mathcal S}_{\mathbf n}=\operatorname{diag}(\sigma_3,\sigma_3).
\label{eq:mat_axis_J}
\end{equation}
Both the electromagnetic energy and its virtual-work
derivative are invariant under the simultaneous rotation
of the system and its integration domain. The covariance
relation in Eq.~\eqref{eq:mat_axis_covariance} therefore
gives the AM balance along $\mathbf n$ within the
corresponding longitudinal-carrier approximation and
for vanishing boundary AM flux,
\begin{equation}
\frac{\mathrm d\widetilde{\mathcal J}_{\mathbf n}^{\mathrm{ph}}}{\mathrm dt}
=\frac{\mathrm i}{8k_\parallel^{(\mathbf n)}}\int_V
\widetilde\Psi_{\mathbf n}^\dagger\widetilde\beta
[\hat{\mathcal H}_{\mathbf n}^{(\alpha)},\hat{\mathcal J}_{\mathbf n}]
\widetilde\Psi_{\mathbf n}\,\mathrm d^3r
=\left\langle\left.\partial_\alpha H_{\mathrm{EM}}\right|_{\mathbf D,\mathbf B}\right\rangle
=-\langle\Gamma_{\mathbf n}^{\mathrm{mat}}\rangle.
\label{eq:mat_SO3_reaction}
\end{equation}
Here $k_\parallel^{(\mathbf n)}$ is the longitudinal wavenumber. For a closed field--material system,
the mechanical response
$\mathrm d\widetilde{\mathcal J}_{\mathbf n}^{\mathrm{mat}}/\mathrm dt
=\langle\Gamma_{\mathbf n}^{\mathrm{mat}}\rangle$
ensures conservation of the combined AM component,
\begin{equation}
\frac{\mathrm d}{\mathrm dt}\left(
\widetilde{\mathcal J}_{\mathbf n}^{\mathrm{ph}}
+\widetilde{\mathcal J}_{\mathbf n}^{\mathrm{mat}}\right)=0.
\label{eq:mat_general_rotation}
\end{equation}

\subsection{Helicity-resolved dynamics.}
In a spin-degenerate medium, electromagnetic duality symmetry
ensures helicity conservation~\cite{fernandez2013,yang2025spinorbitcouplinghelicalwaveguides,yangfeng2025}.
To resolve the roles of $Q_{\pm1}$ and $Q_{\pm2}$ in the two
helicity sectors, we introduce the permutation matrix $\mathsf T$
that reorders the components of $\widetilde\Psi$ as
$(1,2,3,4)\mapsto(1,4\mid2,3)$~\cite{yang2025spinorbitcouplinghelicalwaveguides}.
The wave function, Hamiltonian, metric, and axial spin operator
transform as
\begin{equation}\label{eq:mat_J_reorder}
\begin{gathered}
\Psi=\mathsf T\widetilde\Psi,\qquad
\hat H_\Theta=\mathsf T\hat{\mathcal H}_\Theta\mathsf T^{-1},\\
\beta=\mathsf T\widetilde\beta\mathsf T^{-1}
=\operatorname{diag}(\sigma_3,\sigma_3),\qquad
\hat\Sigma_z=\mathsf T\hat{\mathcal S}_z\mathsf T^{-1}
=\operatorname{diag}(\sigma_3,-\sigma_3).
\end{gathered}
\end{equation}
The permutation preserves rotational covariance and
pseudo-Hermiticity,
$\partial_\Theta\hat H_\Theta=\mathrm i[\hat H_\Theta,\hat J_z]$
and $\hat H_\Theta^\dagger\beta=\beta\hat H_\Theta$, with
$\hat J_z=\hat L_z^{\mathrm{can}}I_4+\hat\Sigma_z$.
At $\Theta=0$, the Hamiltonian separates into two helicity blocks,
\begin{equation}
\hat H_0=
\begin{pmatrix}\hat H_0^{(1)}&0\\0&\hat H_0^{(2)}\end{pmatrix},
\quad
\hat H_0^{(1)}=
\begin{pmatrix}\hat m_1&\hat p_+\\-\hat p_-&-\hat m_2\end{pmatrix},
\quad
\hat H_0^{(2)}=
\begin{pmatrix}\hat m_2&\hat p_-\\-\hat p_+&-\hat m_1\end{pmatrix}.
\label{eq:mat_H_blocks}
\end{equation}
The axial spin projections occur in opposite orders in the two
helicity blocks, giving $\hat S_z^{(1)}=\sigma_3$ and
$\hat S_z^{(2)}=-\sigma_3$.
The corresponding TAM generators are
$\hat J_z^{(a)}=\hat L_z^{\mathrm{can}}I_2+\hat S_z^{(a)}$
($a=1,2$). Each block transforms under axial rotations as
\begin{equation}
\hat H_\Theta^{(a)}
=\mathrm e^{-\mathrm i\Theta\hat J_z^{(a)}}
\hat H_0^{(a)}
\mathrm e^{\mathrm i\Theta\hat J_z^{(a)}},
\qquad a=1,2.
\label{eq:mat_block_rotation}
\end{equation}
Writing $\Psi=(\psi_1,\psi_2)^{\mathrm T}$, we obtain the evolution
equation and the pseudo-Hermiticity relation for each helicity sector,
\begin{equation}
\mathrm i\partial_t\psi_a=\hat H_\Theta^{(a)}\psi_a,\qquad
\hat H_\Theta^{(a)\dagger}\sigma_3
=\sigma_3\hat H_\Theta^{(a)}.
\label{eq:mat_block_dynamics}
\end{equation}

The electromagnetic energy, mechanical torque, and canonical
optical TAM retain their values under the change of basis
and are expressed as sums over the two helicity sectors,
\begin{equation}
\begin{aligned}
\mathcal E_{\mathrm{EM}}
&=\frac1{8k_z}\sum_{a=1}^2\int_V
\psi_a^\dagger\sigma_3\hat H_\Theta^{(a)}\psi_a\,\mathrm d^3r,\\
\langle\Gamma_z^{\mathrm{mat}}\rangle
&=-\frac1{8k_z}\sum_{a=1}^2\int_V
\psi_a^\dagger\sigma_3(\partial_\Theta\hat H_\Theta^{(a)})
\psi_a\,\mathrm d^3r,\\
\mathcal J_z^{\mathrm{ph}}
&=\frac1{8k_z}\sum_{a=1}^2\int_V
\psi_a^\dagger\sigma_3\hat J_z^{(a)}\psi_a\,\mathrm d^3r.
\end{aligned}
\label{eq:mat_block_bilinears}
\end{equation}
Axial rotational symmetry ensures TAM conservation in each
helicity sector~\cite{fernandez2012,bliokh2013dual},
so that changes in SAM and canonical OAM compensate each
other~\cite{allen1992,vanenk1994,bialynicki2011,bliokh2014conserve}.

Hereafter, the subscript $\Theta$ is suppressed on the
constitutive parameters and Hamiltonians, with the subscript
$0$ reserved for the unrotated reference configuration.

\subsection{Mechanical torque and angular-momentum exchange}
We first consider the rank-2 constitutive components $Q_{\pm2}$,
whose contributions to the two helicity blocks are given by
\begin{equation}
\begin{aligned}
\hat H_{Q_2}^{(1)}
&=k_z(Q_{+2}\sigma_+-Q_{-2}\sigma_-),\\
\hat H_{Q_2}^{(2)}
&=k_z(Q_{-2}\sigma_+-Q_{+2}\sigma_-),
\end{aligned}
\label{eq:mat_HQ2}
\end{equation}
where $\sigma_\pm=(\sigma_x\pm\mathrm i\sigma_y)/2$. The rank-2 interaction acts as a spatially dependent coupling potential.
The Heisenberg equation $\dot{\hat k}_\pm=\mathrm i[\hat H,\hat k_\pm]$
yields the corresponding generalized force,
\begin{equation}
\hat F_{Q_2,\pm}^{(1)}=-\partial_\pm\hat H_{Q_2}^{(1)}=-k_z\left[(\partial_\pm Q_{+2})\sigma_+-(\partial_\pm Q_{-2})\sigma_-\right].
\label{eq:mat_Q2_force}
\end{equation}
The rank-2 contributions to the canonical momentum and position dynamics
are $\left.\dot{\hat k}_\pm\right|_{Q_2}^{(1)}=\hat F_{Q_2,\pm}^{(1)}$
and $\left.\dot{\hat r}_\pm\right|_{Q_2}^{(1)}=0$, respectively.
The associated canonical OAM evolution is therefore governed solely by the generalized force.

The Heisenberg equations for the canonical OAM and SAM
associated with the rank-2 coupling are
\begin{equation}
\begin{aligned}
\left.\dot{\hat L}_z^{\mathrm{can}}\right|_{Q_2}^{(1)}
&=\mathrm i[\hat H_{Q_2}^{(1)},\hat L_z^{\mathrm{can}}]
=\mathrm i(r_-\hat F_{Q_2,+}^{(1)}
-r_+\hat F_{Q_2,-}^{(1)})\\
&=-k_z\left[
(\partial_\phi Q_{+2})\sigma_+
-(\partial_\phi Q_{-2})\sigma_-
\right],\\
\left.\dot{\hat S}_z\right|_{Q_2}^{(1)}
&=\mathrm i[\hat H_{Q_2}^{(1)},\sigma_3]
=-2\mathrm i k_z(Q_{+2}\sigma_++Q_{-2}\sigma_-).
\end{aligned}
\label{eq:mat_Q2_split}
\end{equation}
Here, $r_\pm=(x\mp\mathrm i y)/\sqrt{2}$,
$\partial_\pm=(\partial_x\mp\mathrm i\partial_y)/\sqrt{2}$,
and $\partial_\phi=\mathrm i(r_-\partial_+-r_+\partial_-)$.
The OAM and SAM variations arise from the azimuthal gradient
and the off-diagonal spin coupling, respectively.
Their sum gives the TAM evolution,
\begin{equation}
\begin{aligned}
\left.\dot{\hat J}_z^{(1)}\right|_{Q_2}
&=\mathrm i[\hat H_{Q_2}^{(1)},\hat J_z^{(1)}]\\
&=-k_z\left[
(\partial_\phi+2\mathrm i)Q_{+2}\sigma_+
-(\partial_\phi-2\mathrm i)Q_{-2}\sigma_-
\right]
=\partial_\Theta\hat H_{Q_2}^{(1)}.
\end{aligned}
\label{eq:mat_Q2_total}
\end{equation}
The last equality follows from the rigid-rotation law in
Eq.~\eqref{eq:mat_Q_rotation}. Using $\hat S_z^{(2)}=-\sigma_3$,
we obtain the analogous relation for the second helicity block,
$\mathrm i[\hat H_{Q_2}^{(2)},\hat J_z^{(2)}]
=\partial_\Theta\hat H_{Q_2}^{(2)}$.
For an axially symmetric constitutive texture, the rotational
derivative vanishes, and the rank-2 interaction generates
an exchange between SAM and canonical OAM at fixed TAM.

To describe the momentum-dependent coupling induced by $Q_{\pm1}$, we introduce the operators
\begin{equation}
\hat d_1=-(Q_{+1}\hat k_-+\hat k_+Q_{-1}),\qquad
\hat d_2=-(Q_{-1}\hat k_++\hat k_-Q_{+1}),\qquad
\hat O_\pm=\frac12\{Q_{\pm1},\hat k_\pm\}.
\label{eq:mat_Q1_O}
\end{equation}
The rank-1 contributions to the two helicity blocks are
\begin{equation}
\hat H_{Q_1}^{(1)}=\begin{pmatrix}
\hat d_1&-2\hat O_+\\
2\hat O_-&-\hat d_2
\end{pmatrix},\qquad
\hat H_{Q_1}^{(2)}=\begin{pmatrix}
\hat d_2&-2\hat O_-\\
2\hat O_+&-\hat d_1
\end{pmatrix},
\label{eq:mat_HQ1}
\end{equation}
where $\hat d_a=\hat d_a^\dagger$ and $\hat O_-=\hat O_+^\dagger$. The Heisenberg equation for canonical momentum in the first helicity block gives
\begin{equation}
\left.\dot{\hat k}_\pm\right|_{Q_1}^{(1)}
=\mathrm i[\hat H_{Q_1}^{(1)},\hat k_\pm]
=\begin{pmatrix}
(\partial_\pm Q_{+1})\hat k_-+\hat k_+(\partial_\pm Q_{-1})&\{\partial_\pm Q_{+1},\hat k_+\}\\
-\{\partial_\pm Q_{-1},\hat k_-\}&-(\partial_\pm Q_{-1})\hat k_+-\hat k_-(\partial_\pm Q_{+1})
\end{pmatrix}.
\label{eq:mat_Q1_momentum}
\end{equation}
In circular coordinates, the canonical commutation relations and OAM operator are
\begin{equation}
[\hat r_\pm,\hat k_\mp]=\mathrm i,\qquad [\hat r_\pm,\hat k_\pm]=0,\qquad \hat L_z^{\mathrm{can}}=\mathrm i(r_-\hat k_+-r_+\hat k_-).
\label{eq:mat_rk_commutators}
\end{equation}
The corresponding rank-1 velocity contribution is
\begin{equation}
\left.\dot{\hat r}_\pm\right|_{Q_1}^{(1)}
=\mathrm i[\hat H_{Q_1}^{(1)},\hat r_\pm]
=-Q_{\pm1}\sigma_3\pm2Q_{\mp1}\sigma_\mp.
\label{eq:mat_Q1_velocity}
\end{equation}
The off-diagonal components of the velocity operator
provide a mechanism for optical ZB in the
presence of coherence between the positive- and
negative-frequency branches~\cite{Unal1997,KOBE19997,
yang2026bogoliubovdynamicszitterbewegungoptical}.
Both the velocity and canonical momentum dynamics
contribute to the evolution of canonical OAM,
\begin{equation}
\dot{\hat L}_z^{\mathrm{can}}
=\mathrm i[\hat H^{(a)},\hat L_z^{\mathrm{can}}]
=\mathrm i(\dot{\hat r}_-\hat k_+-\dot{\hat r}_+\hat k_-+r_-\dot{\hat k}_+-r_+\dot{\hat k}_-),\qquad a=1,2.
\label{eq:mat_Q1_OAM_consistency}
\end{equation}
Substituting the rank-1 contributions from Eqs.~\eqref{eq:mat_Q1_momentum} and \eqref{eq:mat_Q1_velocity} into Eq.~\eqref{eq:mat_Q1_OAM_consistency}, and using $[\sigma_3,\sigma_\pm]=\pm2\sigma_\pm$ for the SAM evolution, we obtain
\begin{equation}
\left.\dot{\hat L}_z^{\mathrm{can}}\right|_{Q_1}^{(1)}=
\begin{pmatrix}
\hat{\mathcal D}_1&2(\hat O_{+,\phi}-\mathrm i\hat O_+)\\
-2(\hat O_{-,\phi}+\mathrm i\hat O_-)&-\hat{\mathcal D}_2
\end{pmatrix},\qquad
\left.\dot{\hat S}_z^{(1)}\right|_{Q_1}=4\mathrm i(\hat O_+\sigma_++\hat O_-\sigma_-),
\label{eq:mat_Q1_split}
\end{equation}
where $\hat O_{\pm,\phi}=\{\partial_\phi Q_{\pm1},\hat k_\pm\}/2$ and
\begin{equation}
\begin{aligned}
\hat{\mathcal D}_1&=(\partial_\phi Q_{+1})\hat k_-+\hat k_+(\partial_\phi Q_{-1})+\mathrm i(Q_{+1}\hat k_--\hat k_+Q_{-1}),\\
\hat{\mathcal D}_2&=(\partial_\phi Q_{-1})\hat k_++\hat k_-(\partial_\phi Q_{+1})-\mathrm i(Q_{-1}\hat k_+-\hat k_-Q_{+1}).
\end{aligned}
\label{eq:mat_Q1_D}
\end{equation}
Both diagonal and off-diagonal couplings contribute to canonical OAM evolution, while the off-diagonal terms govern SAM evolution. The corresponding equations for the second helicity block follow from $\hat H_{Q_1}^{(2)}$ and $\hat S_z^{(2)}=-\sigma_3$. Combining the orbital and spin contributions in each block and applying Eq.~\eqref{eq:mat_Q_rotation} gives
\begin{equation}
\left.\dot{\hat J}_z^{(a)}\right|_{Q_1}=\mathrm i[\hat H_{Q_1}^{(a)},\hat J_z^{(a)}]=\partial_\Theta\hat H_{Q_1}^{(a)},\qquad a=1,2.
\label{eq:mat_Q1_total}
\end{equation}

For the constitutive contributions associated with $Q_0$
and $q_0$ in Eq.~\eqref{eq:mat_H_blocks}, the Hamiltonian
in the first helicity block for spatially constant $q_0$ reads
\begin{equation}
\hat H_{\mathrm d}^{(1)}=Q_0\hat k_z\sigma_3+\frac{q_0}{k_z}
\begin{pmatrix}
\hat k_+\hat k_-&\hat k_+^2\\
-\hat k_-^2&-\hat k_-\hat k_+
\end{pmatrix}.
\end{equation}
The corresponding velocity contribution is
\begin{equation}
\left.\dot{\hat r}_\pm\right|_0^{(1)}
=\mathrm i[\hat H_{\mathrm d}^{(1)},\hat r_\pm]
=\frac{q_0}{k_z}(\hat k_\pm\sigma_3\mp2\hat k_\mp\sigma_\mp).
\end{equation}
Since the rank-2 coupling is independent of transverse
momentum, $\left.\dot{\hat r}_\pm\right|_{Q_2}^{(a)}=0$
for $a=1,2$.
Combining the background and rank-1 contributions yields
the velocity operators in the two helicity blocks,
\begin{equation}
\begin{aligned}
\dot{\hat r}_\pm^{(1)}
&=\frac{q_0}{k_z}
(\hat\pi_\pm\sigma_3\mp2\hat\pi_\mp\sigma_\mp),\\
\dot{\hat r}_\pm^{(2)}
&=\frac{q_0}{k_z}
(\hat\pi_\pm\sigma_3\pm2\hat\pi_\mp\sigma_\pm),
\end{aligned}
\end{equation}
where
\begin{equation}
\hat\pi_\pm=\hat k_\pm-\widetilde A_\pm,\qquad
\widetilde A_\pm=\frac{k_z}{q_0}Q_{\pm1}.
\label{eq:mat_Q1_gauge}
\end{equation}
The velocity operators are thus governed by the kinetic
momentum $\hat\pi_\pm$, while $\hat k_\pm$ represents
the canonical momentum. In the present wave-function
representation, these momenta correspond to the Abraham
and Minkowski momenta, respectively, under the
quantum--classical correspondence, with their difference
arising from the effective gauge potential induced by
the rank-1 constitutive components $Q_{\pm1}$~\cite{Yang2026Minkowski}.

\begin{figure}[!htbp]
\centering
\includegraphics[width=\textwidth]{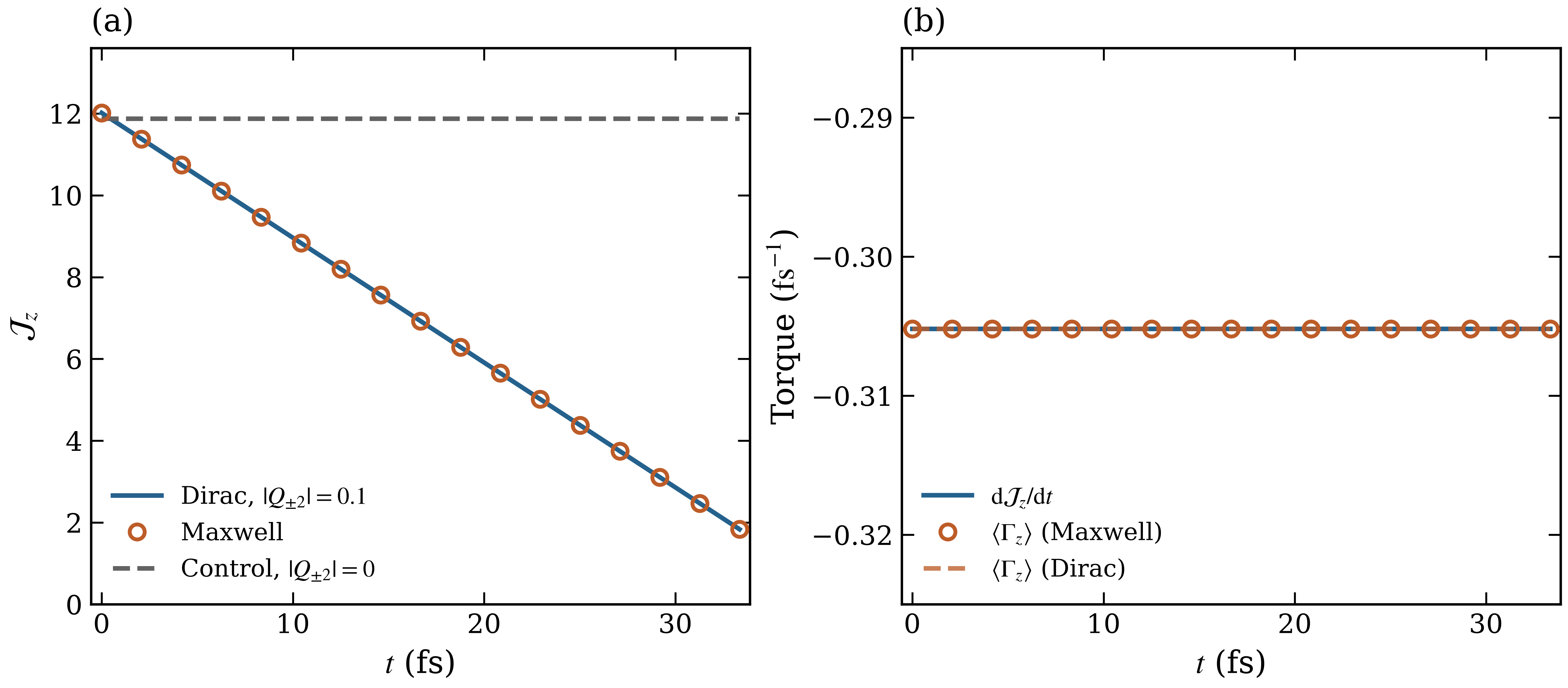}
\caption{AM exchange between light and an anisotropic medium.
(a) Optical TAM evolution for $|Q_{\pm2}|=0.1$ and $0$.
(b) Optical TAM rate and negative material reaction torque
for $|Q_{\pm2}|=0.1$.}
\label{fig:physical_time_AM_balance}
\end{figure}

The rank-1 and rank-2 constitutive couplings obey the
same rotational covariance relation in each helicity block,
\begin{equation}
\mathrm i[\hat H_{Q_n}^{(a)},\hat J_z^{(a)}]
=\partial_\Theta\hat H_{Q_n}^{(a)},
\qquad a=1,2,\quad n=1,2.
\label{eq:mat_Q_unified}
\end{equation}
Summing the contributions from both helicity blocks
according to Eq.~\eqref{eq:mat_block_bilinears} and invoking
the Maxwell virtual-work principle, we recover the TAM
balance for vanishing boundary AM flux,
\begin{equation}
\frac{\mathrm d\mathcal{J}_z}{\mathrm dt}
=-\langle\Gamma_z^{\mathrm{mat}}\rangle.
\label{eq:mat_Q_reaction}
\end{equation}
To verify this relation numerically, we consider a localized
optical wave packet with carrier wavelength
$\lambda_0=1\,\mu\mathrm m$ and width $w=2\,\mu\mathrm m$
propagating in a static, lossless, dual-symmetric anisotropic
medium with $Q_0=q_0=1$, $Q_{\pm1}=0$, and
$Q_{+2}=Q_{-2}=0.1$.
Figure~\ref{fig:physical_time_AM_balance}(a) compares the
optical TAM evolution obtained from the four-component
optical Dirac equation and the six-component Maxwell
equations, with $|Q_{\pm2}|=0$ serving as the isotropic reference.
The agreement between the optical TAM rate and the negative
material reaction torque in
Fig.~\ref{fig:physical_time_AM_balance}(b) confirms the AM
balance in Eq.~\eqref{eq:mat_Q_reaction}.

The constitutive couplings in Eqs.~\eqref{eq:mat_HQ1}
and \eqref{eq:mat_HQ2} admit a Zeeman-like representation,
\begin{equation}
\hat H_{Q_n}^{(a)}
=\hat h_{0,n}^{(a)}I_2
+\hat{\boldsymbol{\mu}}^{(a)}\cdot\boldsymbol{\mathcal B}_{Q_n}^{(a)},
\qquad \hat{\boldsymbol{\mu}}^{(a)}=\hat{\mathbf S}^{(a)},
\label{eq:mat_effective_field}
\end{equation}
where $\boldsymbol{\mathcal B}_{Q_n}^{(a)}$ denotes the effective pseudomagnetic field. In the circular basis, the rank-2 fields are
$\boldsymbol{\mathcal B}_{Q_2}^{(1)}=k_z(Q_{+2},-Q_{-2},0)^T/\sqrt{2}$
and $\boldsymbol{\mathcal B}_{Q_2}^{(2)}=k_z(-Q_{-2},Q_{+2},0)^T/\sqrt{2}$,
with $\hat h_{0,2}^{(a)}=0$. For the rank-1 interaction, the effective fields are operator valued:
$\boldsymbol{\mathcal B}_{Q_1}^{(1)}=(-\sqrt{2}\hat O_+,\sqrt{2}\hat O_-,(\hat d_1+\hat d_2)/2)^T$
and $\boldsymbol{\mathcal B}_{Q_1}^{(2)}=(\sqrt{2}\hat O_-,-\sqrt{2}\hat O_+,-(\hat d_1+\hat d_2)/2)^T$,
where $\hat h_{0,1}^{(1)}=(\hat d_1-\hat d_2)/2$ and $\hat h_{0,1}^{(2)}=(\hat d_2-\hat d_1)/2$. The corresponding Heisenberg equation takes the precession-like form
\begin{equation}
\left.\frac{\mathrm d\hat{\mathbf S}^{(a)}}{\mathrm dt}\right|_{Q_n}
=2s_a\boldsymbol{\mathcal B}_{Q_n}^{(a)}\times\hat{\mathbf S}^{(a)},
\qquad s_1=1,\quad s_2=-1.
\label{eq:mat_pseudospin_precession}
\end{equation}
This relation describes generalized pseudospin dynamics associated with the optical Dirac Hamiltonian~\cite{Kuratsuji1997MaxwellSchrdingerEF,Bliokh2007,yangfeng2025}.

\begin{figure}[!htbp]
\centering
\includegraphics[width=0.82\textwidth]{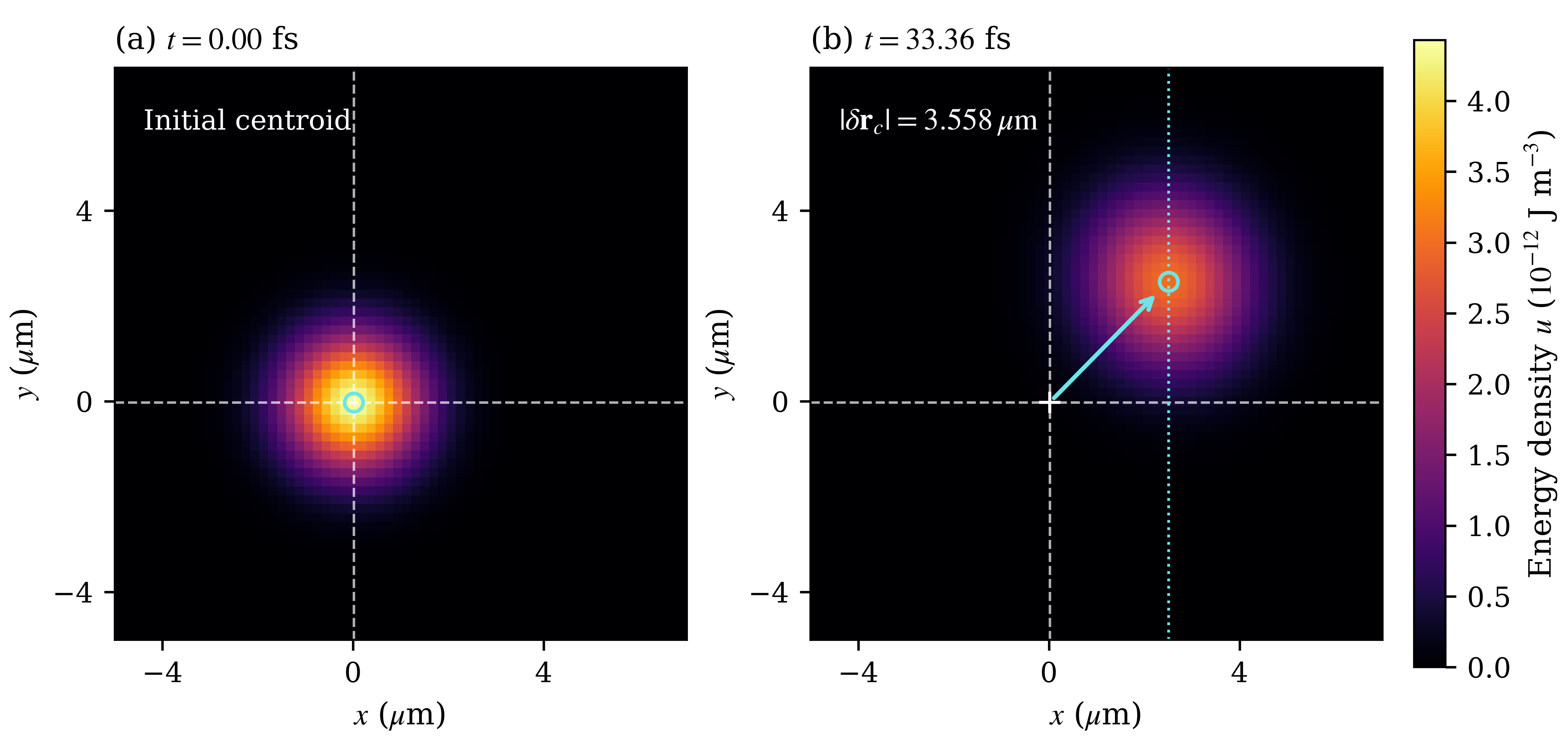}
\caption{
Transverse centroid displacement of the optical wave packet
in the anisotropic medium.
Electromagnetic energy-density distributions at
(a) $t=0$ and (b) $t=33.36\,\mathrm{fs}$ for $|Q_{\pm2}|=0.1$.
The markers indicate the initial and final centroid positions.
}
\label{fig:centroid_shift}
\end{figure}

To relate the TAM evolution to the spatial dynamics of the
wave packet, we decompose the optical TAM into intrinsic
and extrinsic contributions~\cite{oneil2002,bliokh2015transverse},
\begin{equation}
\mathcal J_z=\mathcal J_z^{\mathrm{int}}+(\mathbf r_c\times\mathbf P)_z,
\end{equation}
where $\mathbf r_c$ is the energy-density centroid and
$\mathbf P$ is the total canonical momentum.
Translational symmetry of the homogeneous anisotropic
medium ensures canonical momentum conservation, yielding
\begin{equation}
\frac{\mathrm d\mathcal J_z^{\mathrm{int}}}{\mathrm dt}+(\dot{\mathbf r}_c\times\mathbf P)_z=-\langle\Gamma_z^{\mathrm{mat}}\rangle.
\end{equation}
This relation connects the material reaction torque
with the intrinsic TAM evolution and the transverse
motion of the wave packet.
Figure~\ref{fig:centroid_shift} illustrates the associated
spatial dynamics, with a transverse centroid displacement
of $|\Delta\mathbf r_c|=3.558\,\mu\mathrm{m}$.

\subsection{Spin--orbit conversion in rotationally symmetric media}
Axially symmetric constitutive textures satisfy $(\partial_\phi\pm\mathrm i n)Q_{\pm n}=0$, where the azimuthal variation compensates the rotational weights of the constitutive components. Consequently, $\partial_\Theta\hat H_{Q_n}^{(a)}=0$, and the material reaction torque vanishes. For vanishing boundary terms, TAM is conserved~\cite{philbinallanson2012,bliokh2014conserve,fernandez2012}, while the off-diagonal constitutive couplings mediate SAM--OAM conversion within each helicity sector.

First, consider the rank-2 texture $Q_{\pm2}=\eta r_\pm^2$, where $\eta$ is a real constant, $r_\pm=(r/\sqrt{2})\mathrm e^{\mp\mathrm i\phi}$, and $r=\sqrt{x^2+y^2}$. Since $\partial_\phi Q_{\pm2}=\mp2\mathrm iQ_{\pm2}$, we have $\partial_\Theta\hat H_{Q_2}^{(a)}=0$. In the first dynamical block, the rank-2 Hamiltonian takes the form
\begin{equation}
\hat H_{Q_2}^{(1)}
=k_z\eta\left(r_+^2\sigma_+-r_-^2\sigma_-\right).
\label{eq:single_Q2_example_H}
\end{equation}
The corresponding Heisenberg equations give
\begin{equation}
\begin{aligned}
\left.\frac{\mathrm d\hat L_z^{\mathrm{can}}}{\mathrm dt}\right|_{Q_2}^{(1)}
&=2\mathrm i k_z\eta\left(r_+^2\sigma_++r_-^2\sigma_-\right),\\
\left.\frac{\mathrm d\hat S_z^{(1)}}{\mathrm dt}\right|_{Q_2}
&=-2\mathrm i k_z\eta\left(r_+^2\sigma_++r_-^2\sigma_-\right).
\end{aligned}
\label{eq:single_Q2_check}
\end{equation}
The factors $r_\pm^2\propto\mathrm e^{\mp2\mathrm i\phi}$ shift the OAM index by $\mp2$ as $\sigma_\pm$ changes the spin index by $\pm2$, giving the selection rule $\Delta\ell=-\Delta s_z=\pm2$~\cite{PhysRevA.106.043513}. SAM--OAM conversion has been observed in focusing,
scattering, and imaging systems~\cite{zhao2007,bliokh2010,bliokh2011focus}
and in a rotationally symmetric $q$-plate ($q=1$),
where reversing the handedness of the incident circular
polarization switched the vortex charge of the converted
beam from $+2$ to $-2$~\cite{PhysRevLett.96.163905}.

The same selection rule arises from a rank-1 texture through its coupling to the transverse momentum. Consider the axially symmetric twist texture~\cite{yangfeng2025}
\begin{equation}
Q_{+1}=-\mathrm i\tau r_+,\qquad
Q_{-1}=\mathrm i\tau r_-,
\label{eq:mat_Q1_texture}
\end{equation}
where $\tau$ is a real constant. Here $\partial_\phi Q_{\pm1}=\mp\mathrm iQ_{\pm1}$ again implies $\partial_\Theta\hat H_{Q_1}^{(a)}=0$. Substituting these components into Eq.~\eqref{eq:mat_HQ1} gives
\begin{equation}
\hat H_{Q_1}^{(1)}
=\begin{pmatrix}
-\tau(\hat L_z^{\mathrm{can}}+1)&2\mathrm i\tau r_+\hat k_+\\
2\mathrm i\tau r_-\hat k_-&\tau(\hat L_z^{\mathrm{can}}-1)
\end{pmatrix}.
\label{eq:mat_Q1_example_H}
\end{equation}
The rank-1 Hamiltonian combines diagonal orbital terms with off-diagonal momentum-dependent couplings. The diagonal terms commute with $\hat L_z^{\mathrm{can}}$ and $\hat S_z^{(1)}$, while the off-diagonal terms govern their mutual conversion,
\begin{equation}
\begin{aligned}
\left.
\frac{\mathrm d\hat L_z^{\mathrm{can}}}{\mathrm dt}
\right|_{Q_1}^{(1)}
&=4\tau
\left(
r_-\hat k_-\sigma_-
-r_+\hat k_+\sigma_+
\right),\\
\left.
\frac{\mathrm d\hat S_z^{(1)}}{\mathrm dt}
\right|_{Q_1}
&=-4\tau
\left(
r_-\hat k_-\sigma_-
-r_+\hat k_+\sigma_+
\right).
\end{aligned}
\label{eq:mat_Q1_example_LS}
\end{equation}
The same compensation holds in the second dynamical block, where $\hat S_z^{(2)}=-\sigma_3$. Both rank-1 and rank-2 interactions therefore satisfy
\begin{equation}
\left.
\frac{\mathrm d\hat L_z^{\mathrm{can}}}{\mathrm dt}
\right|_{Q_n}^{(a)}
=
-\left.
\frac{\mathrm d\hat S_z^{(a)}}{\mathrm dt}
\right|_{Q_n},
\qquad
\left.
\frac{\mathrm d\hat J_z^{(a)}}{\mathrm dt}
\right|_{Q_n}=0.
\label{eq:single_Q2_check_conservation}
\end{equation}
Electromagnetic duality symmetry preserves helicity, while axial rotational symmetry constrains the SAM--OAM exchange through TAM conservation. Breaking axial symmetry permits AM transfer between the optical field and the medium, with the reaction torque determined by the Maxwell virtual-work relation.

\begin{figure*}[!htbp]
\centering
\includegraphics[width=\textwidth,height=0.5\textheight,
keepaspectratio]{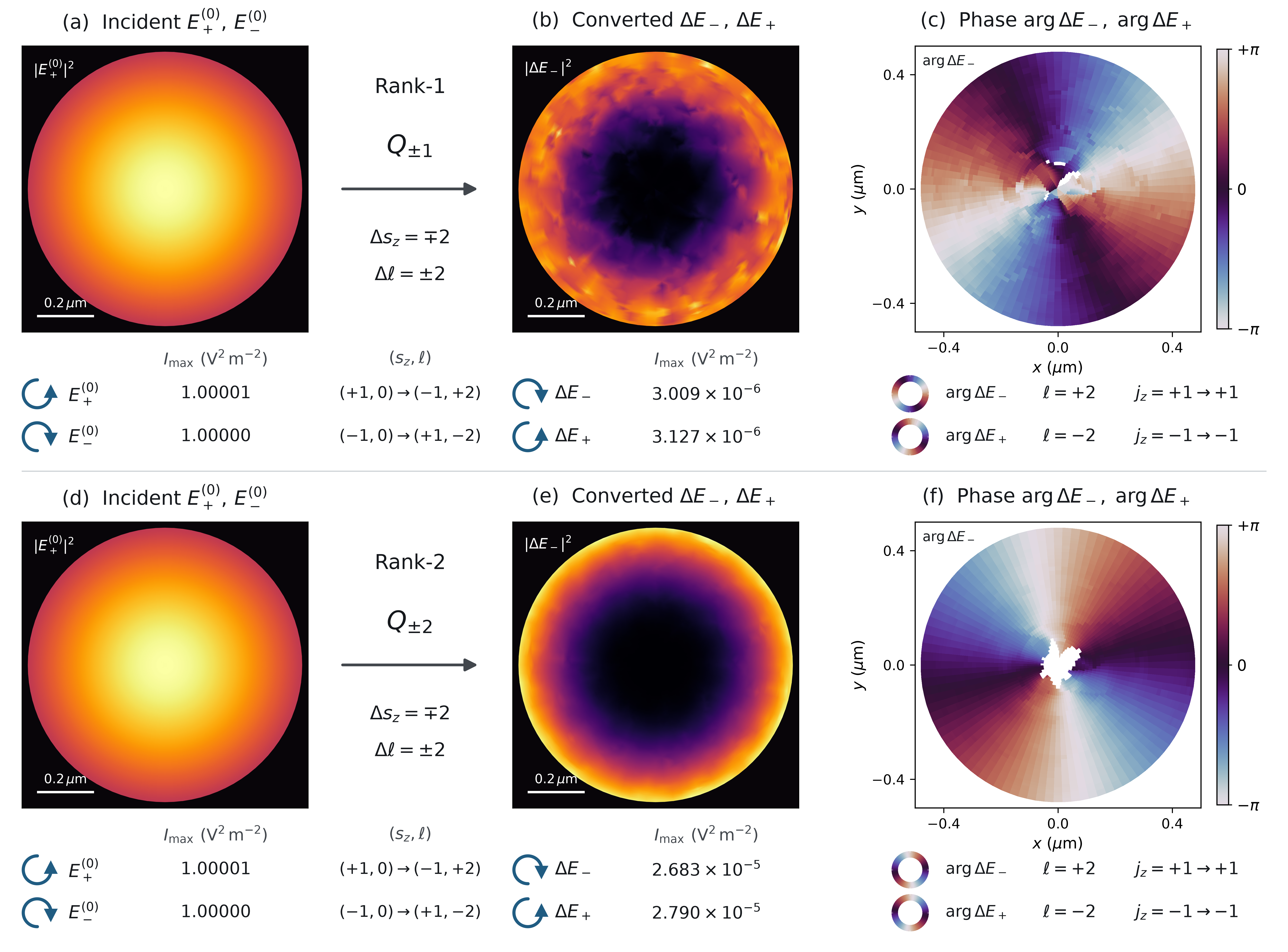}
\caption{SAM--OAM conversion for the rank-1 texture
$Q_{\pm1}$ (a)--(c) and the rank-2 texture $Q_{\pm2}$ (d)--(f).
From left to right, the maps show $|E_+^{(0)}|^2$,
$|\Delta E_-|^2$, and $\arg(\Delta E_-)$, with results for
both incident circular polarizations summarized beneath each row.}
\label{fig:dirac-mode-conversion}
\end{figure*}

We perform full-wave Maxwell simulations for a spherical
medium of radius $R=0.6~\mu\mathrm{m}$ illuminated by a
circularly polarized Gaussian beam of wavelength
$\lambda=1~\mu\mathrm{m}$ and beam width $w=0.8~\mu\mathrm{m}$.
We set $\tau R=0.02$ for the rank-1 texture and
$\eta R^2/2=0.02$ for the rank-2 texture.
As shown in Fig.~\ref{fig:dirac-mode-conversion}, both
textures induce the conversion
$(s_z,\ell)=(+1,0)\rightarrow(-1,+2)$.
Reversing the incident circular polarization gives
$(-1,0)\rightarrow(+1,-2)$.
The corresponding phase windings of $+4\pi$ and $-4\pi$
around the beam axis are consistent with the common
selection rule $\Delta\ell=-\Delta s_z=\pm2$.

\section{\texorpdfstring{$\gamma^5$}{γ⁵} Coupling and Angular Momentum Exchange}
\label{sec:general_gamma5_torque}
The mismatch between the electric and magnetic constitutive
tensors breaks electromagnetic duality symmetry~\cite{fernandez2013}
and introduces $\gamma^5$-dependent interblock couplings in
the optical Dirac Hamiltonian~\cite{PhysRevA.106.043513}.
We decompose the inverse constitutive tensors into their
average and mismatch components,
\begin{equation}
\overline\Gamma=\frac{\boldsymbol\varepsilon^{-1}+\boldsymbol\mu^{-1}}{2},\qquad
\delta\Gamma=\frac{\boldsymbol\varepsilon^{-1}-\boldsymbol\mu^{-1}}{2}.
\label{eq:gen_gamma5_delta_Gamma}
\end{equation}
The operators $\overline{\hat m}_{1,2}$ and
$\overline{\hat p}_\pm$ are constructed from $\overline\Gamma$,
while $\delta\hat m_{1,2}$ and $\delta\hat p_\pm$ are obtained
from $\delta\Gamma$. In the reordered helicity basis,
the Hamiltonian takes the form
$\hat H=\hat H_{\mathrm{sd}}+\hat H_{\gamma^5}$, with
\begin{equation}
\hat H=\begin{pmatrix}
\hat H_{0}^{(1)}&\hat C_{12}\\
\hat C_{21}&\hat H_{0}^{(2)}
\end{pmatrix},\qquad
\hat C_{12}=\begin{pmatrix}
\delta\hat p_+&\delta\hat m_1\\
-\delta\hat m_2&-\delta\hat p_-
\end{pmatrix},\qquad
\hat C_{21}=\begin{pmatrix}
\delta\hat p_-&\delta\hat m_2\\
-\delta\hat m_1&-\delta\hat p_+
\end{pmatrix}.
\label{eq:gen_gamma5_coupling_blocks}
\end{equation}
The diagonal blocks constitute $\hat H_{\mathrm{sd}}$
and retain the structure of Eq.~\eqref{eq:mat_H_blocks},
with coefficients obtained from $\overline\Gamma$.
The off-diagonal blocks constitute $\hat H_{\gamma^5}$,
whose contribution to SAM dynamics is
\begin{equation}
\mathrm i[\hat H_{\gamma^5},\hat\Sigma_z]
=2\mathrm i\begin{pmatrix}
0_2&-\operatorname{diag}(\delta\hat p_+,\delta\hat p_-)\\
\operatorname{diag}(\delta\hat p_-,\delta\hat p_+)&0_2
\end{pmatrix}.
\label{eq:gen_gamma5_spin_conversion}
\end{equation}
The $\delta\hat m_{1,2}$ terms couple the reference helicity
sectors at fixed axial spin projection, while
$\delta\hat p_\pm$ introduce additional SAM--OAM
conversion channels.
\subsection{SAM--OAM conversion.}
\begin{figure}[!htbp]
\centering
\includegraphics[width=.9\linewidth]{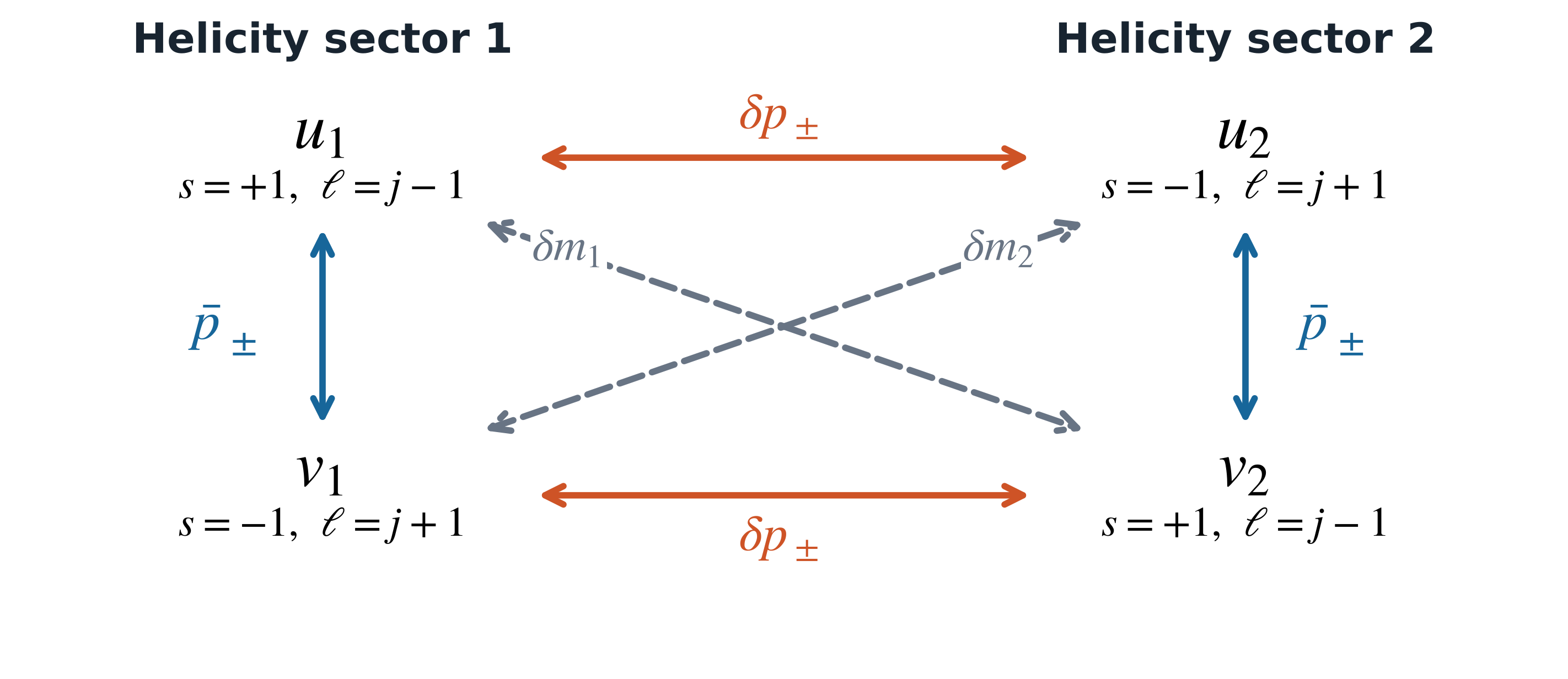}
\caption{Solid arrows denote SAM--OAM conversion with
$\Delta\ell=-\Delta s_z=\pm2$, and dashed arrows denote
interblock coupling at fixed SAM and OAM.}
\label{fig:gamma5_helicity_coupling}
\end{figure}

Consider a transversely inhomogeneous isotropic medium with
$\boldsymbol\varepsilon^{-1}=g_D(r_\perp)I_3$ and
$\boldsymbol\mu^{-1}=g_B(r_\perp)I_3$, where
$\overline g=(g_D+g_B)/2$ and $\delta g=(g_D-g_B)/2$.
The radial dependence of both constitutive tensors ensures
axial rotational symmetry, so that
$[\hat H_{\mathrm{sd}},\hat J_z]
=[\hat H_{\gamma^5},\hat J_z]=0$.
The optical evolution therefore preserves each TAM eigenspace.
With $\hat\Sigma_z=\operatorname{diag}(1,-1,-1,1)$,
a TAM eigenstate satisfying $\hat J_z\Psi^{(j)}=j\Psi^{(j)}$
takes the form
\begin{equation}
\Psi^{(j)}=\begin{pmatrix}
u_1(r_\perp)\mathrm e^{\mathrm i(j-1)\phi}\\
v_1(r_\perp)\mathrm e^{\mathrm i(j+1)\phi}\\
u_2(r_\perp)\mathrm e^{\mathrm i(j+1)\phi}\\
v_2(r_\perp)\mathrm e^{\mathrm i(j-1)\phi}
\end{pmatrix},
\label{eq:gen_gamma5_fixed_j}
\end{equation}
where $u_a$ and $v_a$ denote the radial amplitudes of the
positive- and negative-frequency reference components,
respectively~\cite{yangfeng2025}, in helicity block $a=1,2$,
with the longitudinal and temporal dependence implicit.
All four components share the TAM eigenvalue $j$, with
axial SAM eigenvalues $s_z=\pm1$ and canonical OAM
eigenvalues $\ell=j-s_z$.
The momentum-dependent intrablock and interblock couplings
responsible for SAM--OAM conversion in the fixed-$j$
subspace, $\overline{\hat p}_\pm=\hat k_\pm\overline g\hat k_\pm/k_z$
and $\delta\hat p_\pm=\hat k_\pm\delta g\hat k_\pm/k_z$,
respectively, satisfy
\begin{equation}
[\hat L_z^{\mathrm{can}},\overline{\hat p}_\pm]
=\mp2\overline{\hat p}_\pm,\qquad
[\hat L_z^{\mathrm{can}},\delta\hat p_\pm]
=\mp2\delta\hat p_\pm.
\label{eq:gen_gamma5_selection_rule}
\end{equation}
As illustrated in Fig.~\ref{fig:gamma5_helicity_coupling},
the intrablock terms $\overline{\hat p}_\pm$ couple $u_a$
and $v_a$ within each helicity block, while the interblock
terms $\delta\hat p_\pm$ couple $u_1$ with $u_2$ and $v_1$
with $v_2$. Both spin-flip channels obey the selection rule
$\Delta\ell=-\Delta s_z=\pm2$. The interblock terms
$\delta\hat m_{1,2}$ connect $u_1$ with $v_2$ and $v_1$
with $u_2$ at fixed SAM and OAM, thereby modifying the
relative amplitudes and phases of the coupled components.

\begin{figure*}[!htbp]
\centering
\includegraphics[width=\textwidth]{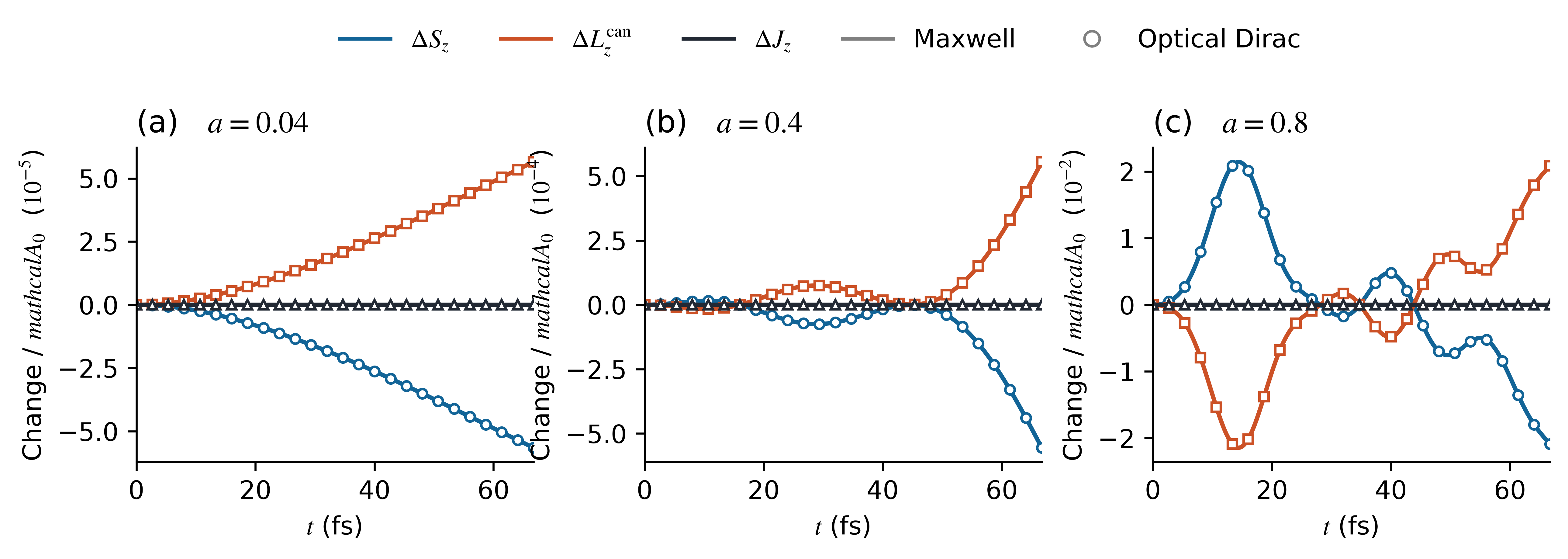}
\caption{SAM--OAM conversion at $j=1$ for (a) $a=0.04$, (b) $a=0.4$, and (c) $a=0.8$. Lines and symbols represent independent Maxwell and optical Dirac calculations, respectively.}
\label{fig:gamma5_spin_orbit}
\end{figure*}

For a state of fixed TAM $j$, the SAM and canonical OAM are
\begin{equation}
\begin{gathered}
\mathcal S_z=\frac{1}{8k_z}\int_V(\Psi^{(j)})^\dagger\beta\hat\Sigma_z\Psi^{(j)}\,\mathrm d^3r,
\ifdim\linewidth<375pt \\ \else \qquad \fi
\mathcal L_z^{\mathrm{can}}=\frac{1}{8k_z}\int_V(\Psi^{(j)})^\dagger\beta\hat L_z^{\mathrm{can}}\Psi^{(j)}\,\mathrm d^3r.
\end{gathered}
\label{eq:gen_gamma5_component_weights}
\end{equation}
The fixed-$j$ condition gives $\mathcal J_z=\mathcal S_z+\mathcal L_z^{\mathrm{can}}=j\mathcal A$, where $\mathcal A=(8k_z)^{-1}\int_V(\Psi^{(j)})^\dagger\beta\Psi^{(j)}\,\mathrm d^3r$ is the conserved normalization factor associated with $\beta$. For vanishing boundary terms,
\begin{equation}
\dot{\mathcal S}_z=-\dot{\mathcal L}_z^{\mathrm{can}},\qquad \dot{\mathcal J}_z=0.
\label{eq:gen_gamma5_fixed_j_balance}
\end{equation}
We consider the radial mismatch $\delta g=a\exp[-(r_\perp/\lambda_0)^2/4]$ with $\overline g=1$, $\lambda_0=1\,\mu\mathrm m$, and $k_z=2\pi/\lambda_0$. A Gaussian seed in the $u_1$ component, with radial amplitude $\exp[-r_\perp^2/(1.5\lambda_0)^2]$, is projected onto the positive-frequency subspace of each medium at $j=1$ and normalized to $\mathcal A=1$. Figure~\ref{fig:gamma5_spin_orbit} shows compensating changes in SAM and canonical OAM at conserved TAM. The SAM decreases monotonically for $a=0.04$, whereas the exchange direction reverses three times for $a=0.4$ and five times for $a=0.8$.

\subsection{Coherent control of SAM--OAM conversion.}
Since TAM is conserved at fixed $j$, each sign change of
$\dot{\mathcal S}_z$ marks a reversal of SAM--OAM exchange.
To determine how these reversals depend on the relative phases
of the modes, we expand the field in positive-frequency
eigenmodes and define the SAM matrix elements
\begin{equation}
\begin{gathered}
\Psi^{(j)}(t)=\sum_\mu c_\mu\Phi_\mu^{(j)}\mathrm e^{-\mathrm i\omega_\mu^{(j)}t},
\ifdim\linewidth<420pt \\ \else \qquad \fi
S_{\mu\nu}=\frac{1}{8k_z}\int_V\bigl(\Phi_\mu^{(j)}\bigr)^\dagger\beta\hat\Sigma_z\Phi_\nu^{(j)}\,\mathrm d^3r.
\end{gathered}
\label{eq:gen_gamma5_positive_modes}
\end{equation}
We choose the modes to be $\beta$-orthonormal and order them by
increasing eigenfrequency. Differentiating $\mathcal S_z$ with
respect to time gives
\begin{equation}
\dot{\mathcal S}_z(t)=2\sum_{\mu<\nu}\Delta\omega_{\mu\nu}\operatorname{Im}\!\left[c_\mu^*c_\nu S_{\mu\nu}\mathrm e^{-\mathrm i\Delta\omega_{\mu\nu}t}\right],
\label{eq:gen_gamma5_spectral_rate}
\end{equation}
where $\Delta\omega_{\mu\nu}=\omega_\nu^{(j)}-\omega_\mu^{(j)}$.
Only interference between modes of different frequencies contributes to the rate.

\noindent\textit{Phase control with three guided modes.}---For two modes, changing the relative phase simply shifts
the SAM oscillation in time. With three modes, adjusting the phase
of just one mode can add or remove a pair of reversals in
SAM--OAM exchange without changing the modal weights.

We consider a polytetrafluoroethylene (PTFE) rod of radius $R=25\,\mathrm{mm}$ and relative permittivity $\varepsilon_r=2.05$ in air.
At $k_zR=6$, we select the $j=+1$ branches of $\mathrm{HE}_{11}$, $\mathrm{EH}_{11}$, and $\mathrm{HE}_{12}$, labeled $1$, $2$, and $3$ in order of increasing frequency.
Their common axial phase cancels from each beat.
We normalize each mode to unit $\beta$ norm per unit length and choose $E_z(R,0)$ real and positive at the observation plane.
At a common time origin, we set
\begin{equation}
\mathbf c(\phi_1)=(\sqrt{0.30}\,\mathrm e^{\mathrm i\phi_1},\sqrt{0.15},\sqrt{0.55}),
\label{eq:gen_gamma5_switch_states}
\end{equation}
where $\phi_1=\pi$ and $0$ define states $B$ and $C$, respectively.

Let $R_{\mu\nu}(t)$ denote the contribution of pair $\mu\nu$ to Eq.~\eqref{eq:gen_gamma5_spectral_rate} in $C$.
Varying $\phi_1$ multiplies $c_1^*c_2$ and $c_1^*c_3$ by $\mathrm e^{-\mathrm i\phi_1}$ and leaves $c_2^*c_3$ unchanged.
The half-sum and half-difference of the two rates isolate the slow beat and the combined contribution of the two fast beats, respectively,
\begin{equation}
\begin{gathered}
\tfrac12\bigl(\dot{\mathcal S}_{z,C}+\dot{\mathcal S}_{z,B}\bigr)=R_{23},
\ifdim\linewidth<360pt \\ \else \qquad \fi
\tfrac12\bigl(\dot{\mathcal S}_{z,C}-\dot{\mathcal S}_{z,B}\bigr)=R_{12}+R_{13}.
\end{gathered}
\label{eq:gen_gamma5_phase_cycle}
\end{equation}
\begin{figure*}[!htbp]
\centering
\includegraphics[width=\textwidth]{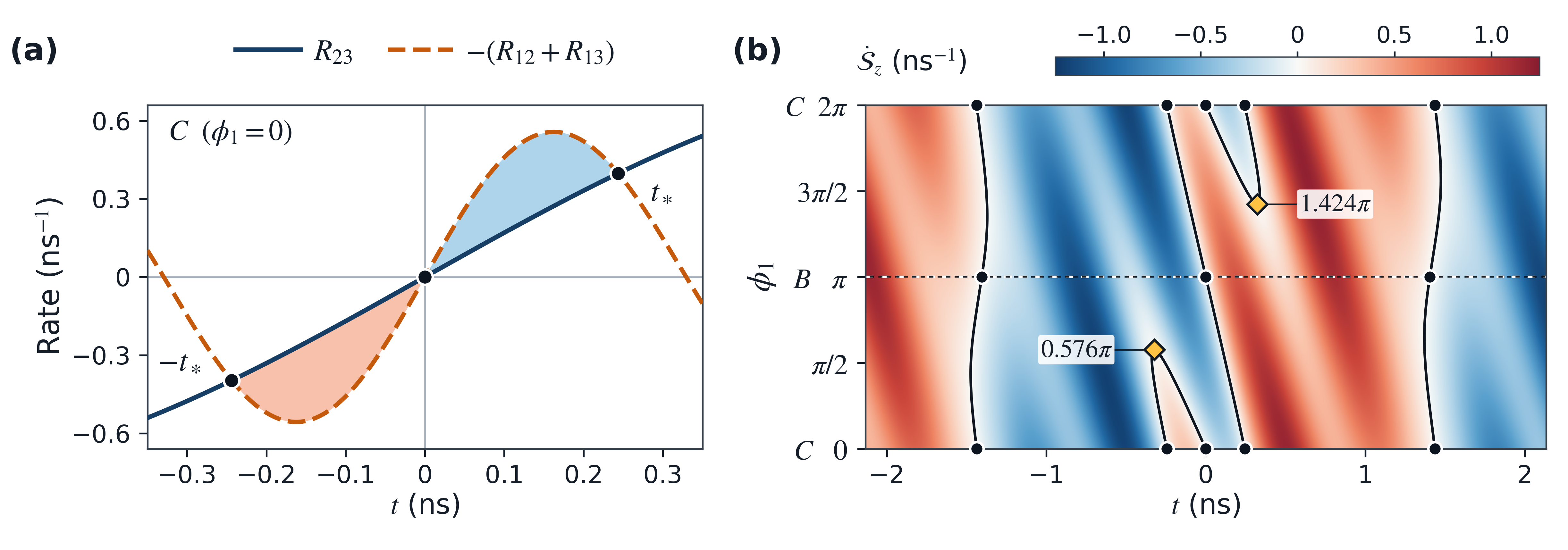}
\caption{Phase control of SAM--OAM exchange in the PTFE rod, reconstructed from three guided modes computed in COMSOL. (a) The intersections of $R_{23}$ and $-(R_{12}+R_{13})$ mark the three central reversals in $C$. (b) SAM rate versus time and initial phase of $\mathrm{HE}_{11}$. Black curves trace $\dot{\mathcal S}_z=0$, dots mark reversals in $B$ and $C$, and gold diamonds mark double zeros. In both panels, red and blue shading indicate OAM-to-SAM and SAM-to-OAM transfer, respectively.}
\label{fig:gamma5_rod_pairs}
\label{fig:gamma5_rod_phase_map}
\end{figure*}
\noindent Figure~\ref{fig:gamma5_rod_pairs}(a) compares $R_{23}$ with $-(R_{12}+R_{13})$. By Eq.~\eqref{eq:gen_gamma5_phase_cycle}, their sum gives $\dot{\mathcal S}_{z,B}$ and their difference gives $\dot{\mathcal S}_{z,C}$.
Both curves rise through the origin, but the dashed curve is steeper because the factor $(\Delta\omega_{\mu\nu})^2$ in $\ddot{\mathcal S}_z$ favors the two fast beats.
The SAM rate thus crosses zero with a positive slope in $B$ and a negative slope in $C$, turning the central SAM minimum into a maximum.
Beyond their first extrema, the fast beats decrease in magnitude while $|R_{23}|$ continues to grow. The curves intersect again at $t=\pm t_\ast$, giving two SAM minima in $C$.
An independent calculation of the canonical OAM rate confirms $\dot{\mathcal L}_z^{\mathrm{can}}=-\dot{\mathcal S}_z$ to numerical accuracy.

\noindent\textit{Creation and annihilation of reversal pairs.}---Figure~\ref{fig:gamma5_rod_phase_map}(b) traces the reversals as $\phi_1$ varies at fixed modal weights.
The two outer reversals persist throughout the phase sweep.
As $\phi_1$ increases from $0$ to $\pi$, the central SAM maximum merges with the preceding minimum, closing an interval of OAM-to-SAM transfer and reducing the number of reversals from five to three.
Between $\pi$ and $2\pi$, a new pair of extrema emerges at positive times, opening an interval of SAM-to-OAM transfer and restoring five reversals.
At either critical phase $\phi_c$, the SAM rate has a double zero in time ($\dot{\mathcal S}_z=\ddot{\mathcal S}_z=0$) and a nonzero phase derivative.
The duration of the corresponding exchange interval therefore scales as $|\phi_1-\phi_c|^{1/2}$ near threshold.

Switching from $B$ to $C$ also adds two zero crossings of the electromagnetic SAM rate in a fused-silica rod of radius $650\,\mathrm{nm}$ with Sellmeier dispersion~\cite{malitson1965silica}.
In $C$, successive central reversals are separated by a few femtoseconds in silica and hundreds of picoseconds in PTFE.
The longer interval in PTFE makes the change in the central SAM extremum accessible to a microwave measurement.
\subsection{Proposed microwave measurement.}
\begin{figure*}[!htbp]
\centering
\includegraphics[width=.98\textwidth]{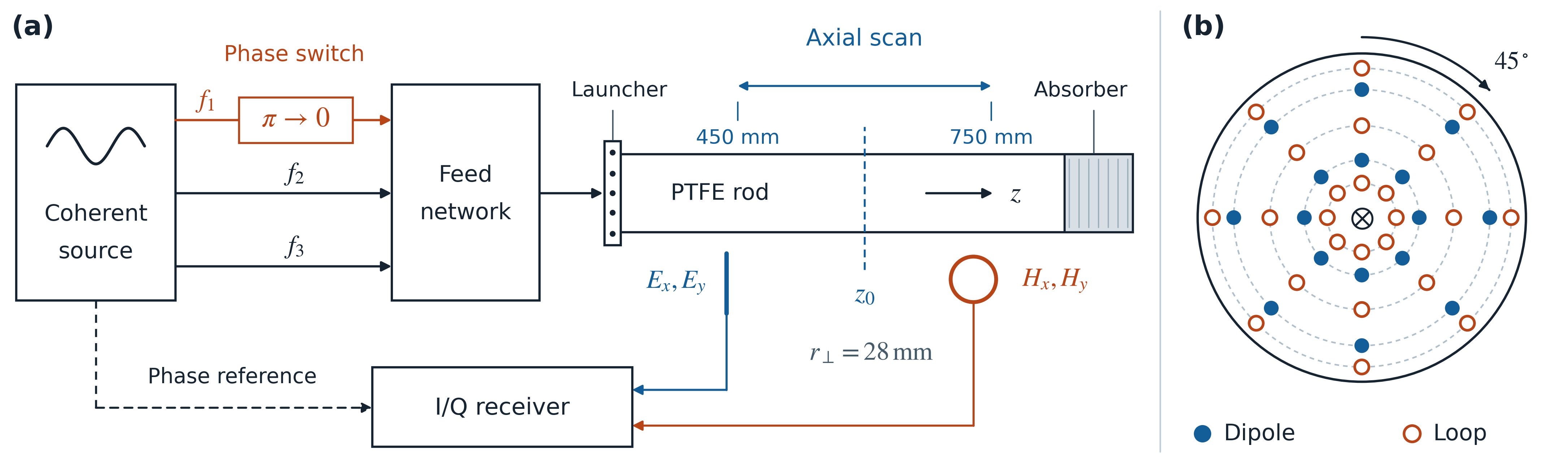}
\caption{Microwave setup. (a) Only the phase of $f_1$ changes.
The receiver shares the source clock. A single circular scan at
$z_0$ suffices for the contrast measurement.
(b) Array viewed along $+z$ (into the page). Ring radii are $8.75$
and $19.50\,\mathrm{mm}$ for the axial dipoles and $5.25$, $14.00$,
and $22.75\,\mathrm{mm}$ for the magnetic loops. The arrow indicates
increasing element index $n$.}
\label{fig:gamma5_microwave_setup}
\end{figure*}

In the proposed microwave experiment, shifting the phase of the
lowest-frequency tone by $\pi$ switches between $B$ and $C$ at
fixed incident powers [Fig.~\ref{fig:gamma5_microwave_setup}(a)].
We use three-dimensional Maxwell simulations of a finite PTFE rod
to test whether the two additional reversals of SAM--OAM exchange
in $C$ persist in the driven field. We then show how to distinguish
the two states by measuring the spin contrast outside the rod.

\noindent\textit{Excitation of the guided modes.}---Three phase-locked
tones $f_1<f_2<f_3$ excite the $j=+1$ branches of $\mathrm{HE}_{11}$,
$\mathrm{EH}_{11}$, and $\mathrm{HE}_{12}$, respectively.
Their frequencies (Table~\ref{tab:gamma5_driven_power}) follow from
the full-vector Maxwell eigenproblem for a uniform rod in air at
$k_z=240\,\mathrm{rad\,m^{-1}}$.
The frequency-domain model in COMSOL uses a $1.20\,\mathrm m$ rod with
$R=25\,\mathrm{mm}$,
$\varepsilon_r=2.05$, $\mu_r=1$, and a graded absorber over the
last $0.15\,\mathrm m$.

The array comprises five concentric rings of eight perfectly
conducting elements, each fed through a $50\,\Omega$ lumped port
[Fig.~\ref{fig:gamma5_microwave_setup}(b)].
The dipoles are $2.5\,\mathrm{mm}$ long and the loops
$2\,\mathrm{mm}$ in diameter.
At $f_i$, element $n$ of ring $r$ receives an incident amplitude
$w_{ir}\mathrm e^{\mathrm i n\pi/4}/\sqrt{8}$, with $n=0,\ldots,7$.

We extract the forward amplitudes at $z_0=0.6\,\mathrm m$ by
reciprocity, choosing $E_z(R,0)$ real and positive for each
reference mode. For $C$, we impose action fractions
$(0.30,0.15,0.55)$ and zero modal phases at $z_0$ on the nominal
mesh. We optimize $w_{ir}$ under these constraints to reproduce
the three ideal beats while suppressing interference between the
guided waves and the residual field. Reversing the sign of all
40 drives at $f_1$ alone prepares $B$.

\begin{table*}[!htbp]
\centering
\caption{Target modes at $z_0$ for both states in the nominal model.
$P_{\rm t}$ and $P_{\rm g}^{+}$ denote the target-mode and total
forward guided powers at each frequency. A linear fit to the unwrapped
modal phase over $0.25\leq z\leq0.95\,\mathrm m$ gives $k_z^{\rm fit}$.
Of the $2.485\,\mathrm W$ incident on the unmatched array,
$99.75\%$ is reflected and $0.040\%$ ($1.00\,\mathrm{mW}$) reaches
the three target modes.}
\label{tab:gamma5_driven_power}
\begingroup
\small\renewcommand{\arraystretch}{1.15}
\begin{tabular*}{.97\textwidth}{@{\extracolsep{\fill}}lrrrr@{}}
\hline
Mode & $f$ (GHz) & $P_{\rm t}$ (mW) & $P_{\rm t}/P_{\rm g}^{+}$ (\%) &
$k_z^{\rm fit}$ ($\mathrm{rad\,m^{-1}}$)\\
\hline
$\mathrm{HE}_{11}$ & 8.46008 & 0.28097 & 99.25 & 240.353\\
$\mathrm{EH}_{11}$ & 9.82899 & 0.15038 & 99.56 & 240.271\\
$\mathrm{HE}_{12}$ & 10.18046 & 0.56865 & 99.00 & 241.725\\
\hline
\end{tabular*}
\endgroup
\end{table*}

\noindent\textit{Phase control at the observation plane.}---With all
ports driven simultaneously at each frequency, we superpose the
three frequency-domain solutions with a common time origin.
At $z_0$, we evaluate $\mathcal S_z$ and $\mathcal L_z^{\mathrm{can}}$
independently over the rod and air out to $r_\perp=75\,\mathrm{mm}$
without modal filtering, applying $-\mathrm i\partial_\phi$ to
the full angular spectrum for the OAM.
We normalize both states by the mean of their diagonal contributions
to $\mathcal A$. The fixed-$k_z$ expressions serve as cross-sectional
diagnostics because the driven field contains several axial wave numbers.

\begin{figure*}[!htbp]
\centering
\includegraphics[width=.83\textwidth]{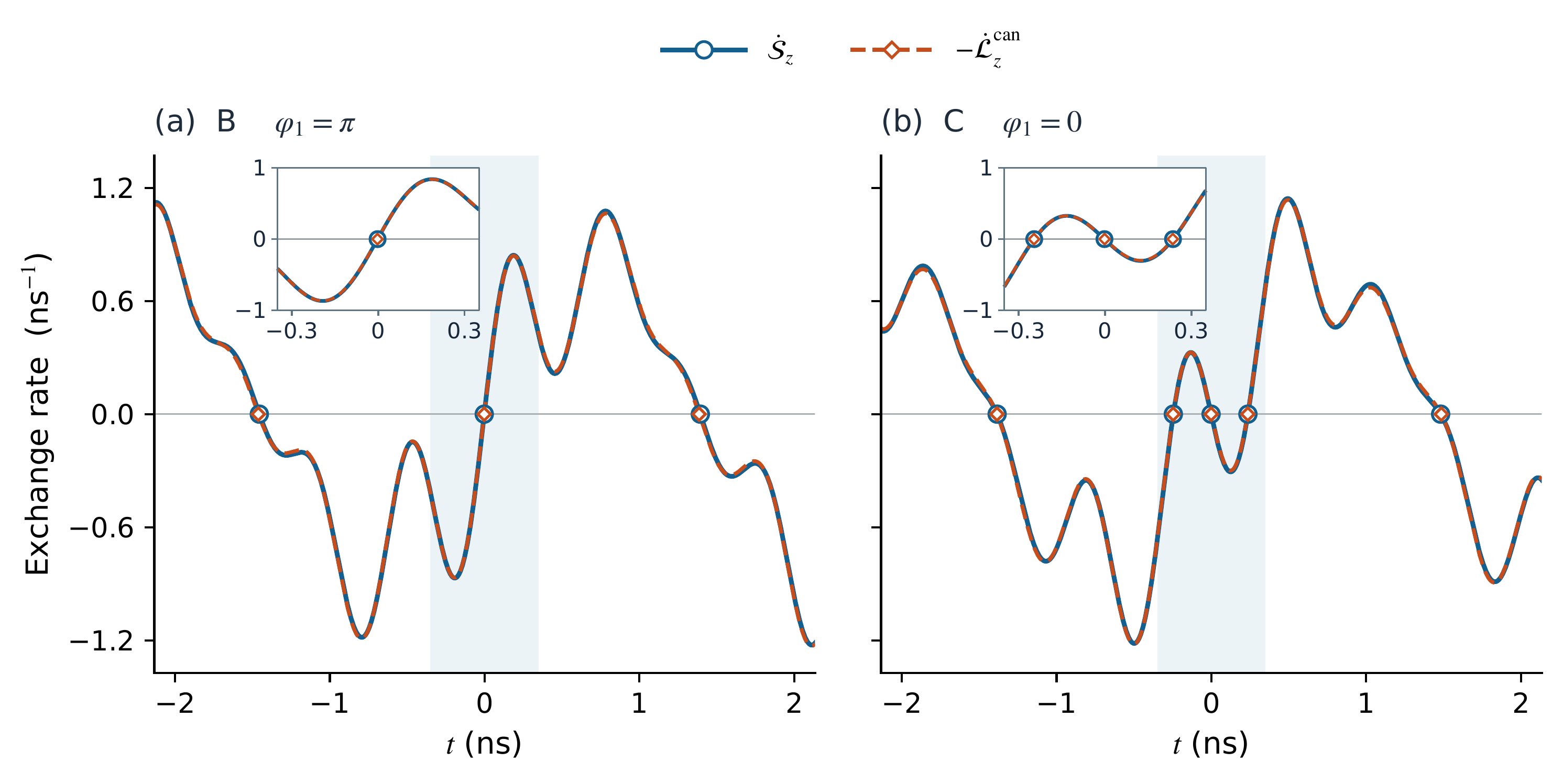}
\caption{SAM and canonical OAM rates at $z_0$ in the nominal
40-port model for (a) $B$ and (b) $C$. Circles and diamonds mark
zero crossings of $\dot{\mathcal S}_z$ (solid) and
$-\dot{\mathcal L}_z^{\mathrm{can}}$ (dashed), respectively.
Equal and opposite rates coincide. Insets show the shaded intervals
on the same scale about the common phase reference $t=0$.}
\label{fig:gamma5_driven_rates}
\end{figure*}

\noindent In the nominal simulation, SAM--OAM exchange reverses
three times in $B$ and five times in $C$ over the interval shown
in Fig.~\ref{fig:gamma5_driven_rates}. At each reversal, the two
rates cross zero in opposite directions.
The phase shift changes the sign of each beat involving $f_1$,
turning the central SAM minimum in $B$ into a maximum flanked by
two minima in $C$.
To distinguish these profiles without resolving individual
reversals, we define the full-section spin contrast
\begin{equation}
\Delta_{\rm S}=\mathcal S_z(0)-\tfrac12[\mathcal S_z(-t_\ast)+\mathcal S_z(t_\ast)].
\label{eq:gen_gamma5_contrast}
\end{equation}
The first SAM minimum after $t=0$ in the ideal state $C$ sets
$t_\ast=0.24381\,\mathrm{ns}$ for both states. We obtain
$\Delta_{\rm S}=-0.149$ in $B$ and $+0.049$ in $C$.

Two mesh refinements at fixed drive weights preserve the reversal
counts in the nominal domain. Moving the scattering boundary from
$75$ to $85\,\mathrm{mm}$ at a fixed integration radius of
$75\,\mathrm{mm}$ adds a mesh-dependent number of SAM reversals
but preserves the OAM counts and the sign of $\Delta_{\rm S}$
in each state.

\noindent\textit{Exterior spin contrast.}---To detect the phase switch
outside the rod, we propose a circular scan at $z_0$ and
$r_\perp=28\,\mathrm{mm}$, $3\,\mathrm{mm}$ from the surface
[Fig.~\ref{fig:gamma5_microwave_setup}(a)].
At each $\omega_i=2\pi f_i$, we reconstruct $\Psi_{\omega_i}$ from
phase-referenced measurements of the transverse electric and
magnetic fields at 72 equally spaced azimuths.

We normalize the signal using only the fields on the probe circle.
The normalization factor $\mathcal N_{\rm ext}=\sum_{i=1}^3
\langle\Psi_{\omega_i}^\dagger\Psi_{\omega_i}\rangle_\phi$ is
proportional to the transverse field energy density averaged over
time and around the circle. Here $\langle\cdot\rangle_\phi$ denotes
the azimuthal average. The phase shift leaves $\mathcal N_{\rm ext}$
unchanged.
For $\Psi(t)=\sum_{i=1}^3\Psi_{\omega_i}\mathrm e^{-\mathrm i\omega_i t}$,
the normalized exterior spin signal is
$\mathcal S_z^{\rm ext}(t)=
\langle\Psi^\dagger(t)\beta\hat\Sigma_z\Psi(t)\rangle_\phi/
\mathcal N_{\rm ext}$.
\begin{figure}[!htbp]
\centering
\includegraphics[width=.72\linewidth]{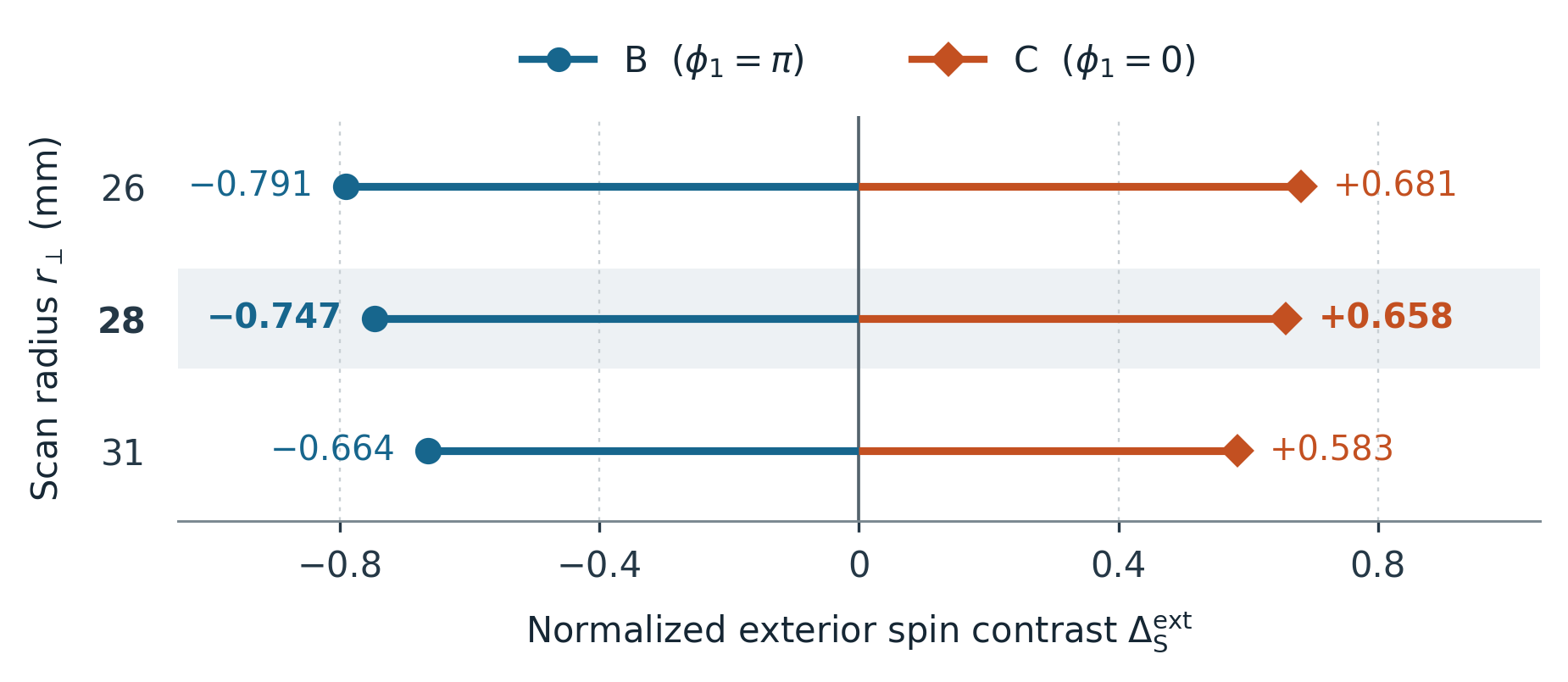}
\caption{Simulated exterior spin contrast $\Delta_{\rm S}^{\rm ext}$
at $z_0$ for $B$ (blue circles) and $C$ (orange diamonds).
Each row represents a 72-point circular scan. Shading marks the
proposed probe radius of $28\,\mathrm{mm}$.}
\label{fig:gamma5_exterior_spin_contrast}
\end{figure}
Applying Eq.~\eqref{eq:gen_gamma5_contrast} to
$\mathcal S_z^{\rm ext}$ at the same delay $t_\ast$ gives
$\Delta_{\rm S}^{\rm ext}$. We compare only the signs of the
two contrasts because their spatial weights and normalizations differ.
At $28\,\mathrm{mm}$, $\Delta_{\rm S}^{\rm ext}$ changes from
$-0.747$ in $B$ to $+0.658$ in $C$. Its sign agrees with that of
$\Delta_{\rm S}$ for both states at all three radii
(Fig.~\ref{fig:gamma5_exterior_spin_contrast}).
Thus, in the nominal model, the exterior spin signal at $t=0$
and $t=\pm t_\ast$ suffices to distinguish the two phase settings.

\subsection{Mechanical AM exchange.}
The average and mismatch tensors contribute additively to the material torque. For monochromatic fields, the Maxwell virtual-work contribution of $\delta\Gamma$ is
\begin{equation}
\langle\Gamma_z^{\gamma^5}\rangle=-\frac14\int_V\left[\mathbf D^\dagger(\partial_\Theta\delta\Gamma)\mathbf D-\mathbf B^\dagger(\partial_\Theta\delta\Gamma)\mathbf B\right]\mathrm d^3r.
\label{eq:gen_gamma5_mechanical_torque}
\end{equation}
For the radial medium considered above, both inverse constitutive tensors are invariant under axial rotation, and the axial material torque vanishes. For an azimuthal mismatch $\delta g=g_n(r_\perp)\cos(n\phi)$, a rigid material rotation gives $\delta g_\Theta=g_n(r_\perp)\cos[n(\phi-\Theta)]$. At $\Theta=0$, the torque becomes
\begin{equation}
\langle\Gamma_z^{\gamma^5}\rangle=-\frac n4\int_V g_n(r_\perp)\sin(n\phi)\bigl(|\mathbf D|^2-|\mathbf B|^2\bigr)\,\mathrm d^3r.
\label{eq:gen_gamma5_isotropic_torque}
\end{equation}
Rotational covariance, $\partial_\Theta\hat H_{\gamma^5}=\mathrm i[\hat H_{\gamma^5},\hat J_z]$, gives $\left.\dot{\mathcal J}_z\right|_{\gamma^5}=-\langle\Gamma_z^{\gamma^5}\rangle$ for vanishing boundary terms. Adding the contribution from $\overline\Gamma$ yields the complete AM balance $\mathrm d\mathcal J_z/\mathrm dt=-\langle\Gamma_z^{\mathrm{mat}}\rangle$.

\section{Magnetoelectric coupling and angular momentum dynamics}
\label{sec:mat_magnetoelectric}
We now extend the optical Dirac formulation to include
magnetoelectric coupling between the electric and magnetic
fields~\cite{Kim2020Topological,MackayLakhtakia2010},
\begin{equation}
\begin{pmatrix}\mathbf D\\\mathbf B\end{pmatrix}
=\begin{pmatrix}\boldsymbol\varepsilon&\boldsymbol\xi\\\boldsymbol\zeta&\boldsymbol\mu\end{pmatrix}
\begin{pmatrix}\mathbf E\\\mathbf H\end{pmatrix},
\label{eq:mat_ME_constitutive}
\end{equation}
where $\boldsymbol\xi$ and $\boldsymbol\zeta$ describe the
magnetoelectric response and satisfy
$\boldsymbol\zeta=\boldsymbol\xi^\dagger$ in the lossless,
nondispersive model considered here.
To first order in the magnetoelectric coupling, the optical
Dirac equation derived in Appendix~\ref{app:maxwell_six_to_four}
reads
\begin{equation}
\mathrm i\partial_t\Psi=(\hat H_{\mathrm{sd}}+\hat H_{\gamma^5}+\delta\hat H_{\mathrm{ME}})\Psi,
\label{eq:mat_ME_H_total}
\end{equation}
where $\hat H_{\mathrm{sd}}+\hat H_{\gamma^5}$ is given by
Eq.~\eqref{eq:gen_gamma5_coupling_blocks}. In the reordered
helicity basis, the magnetoelectric correction takes the
compact form
\begin{equation}
\delta\hat H_{\mathrm{ME}}=\frac{\mathrm i k_z}{2}
T\begin{pmatrix}
\hat{\mathsf A}&\hat{\mathsf B}\\
\hat{\mathsf B}&\hat{\mathsf A}
\end{pmatrix}T^{-1},
\label{eq:mat_ME_H4}
\end{equation}
with the $2\times2$ operators
\begin{equation}
\hat{\mathsf A}=\hat{\mathsf X}\sigma_3-\sigma_3\hat{\mathsf X}^\dagger,\qquad
\hat{\mathsf B}=-\hat{\mathsf X}\sigma_3-\sigma_3\hat{\mathsf X}^\dagger,\qquad
\hat{\mathsf X}=\hat P^\dagger M\hat P,
\label{eq:mat_ME_AB}
\end{equation}
where $M=\boldsymbol\varepsilon^{-1}\boldsymbol\xi\boldsymbol\mu^{-1}$.
The explicit matrix elements of $\delta\hat H_{\mathrm{ME}}$
are given in Eq.~\eqref{eq:app6_ME_H}. To isolate the effects of chiral and omega-type magnetoelectric
couplings on AM dynamics, we consider isotropic
electric and magnetic responses,
$\boldsymbol\varepsilon^{-1}=g_D I_3$ and
$\boldsymbol\mu^{-1}=g_B I_3$, with real positive scalar
functions $g_D$ and $g_B$.

\subsection{Chiral magnetoelectric coupling.}
We first consider reciprocal chiral coupling~\cite{Lekner1996Chiral,Lindell1994Chiral}, characterized by $\boldsymbol\xi=\mathrm i\kappa I_3$ and $\boldsymbol\zeta=-\mathrm i\kappa I_3$, where $\kappa=\kappa(\mathbf r)$ is a real scalar chirality parameter at the carrier frequency. Chirality-dependent optical forces and torques have been investigated for chiral dipoles and particles~\cite{canaguier2013,WangChan2014}. The inverse magnetoelectric tensor is $M=\mathrm i\kappa_{\mathrm{eff}}I_3$, with the effective chirality parameter $\kappa_{\mathrm{eff}}=g_Dg_B\kappa$. The local transverse contribution to Eq.~\eqref{eq:mat_ME_H4} in the reordered helicity basis is
\begin{equation}
\delta\hat H_\kappa=\begin{pmatrix}\delta\hat H_\kappa^{(1)}&0\\0&\delta\hat H_\kappa^{(2)}\end{pmatrix},\qquad \delta\hat H_\kappa^{(a)}=-k_z\kappa_{\mathrm{eff}}\hat S_z^{(a)},\quad a=1,2.
\label{eq:mat_chiral_reordered}
\end{equation}
The local transverse chiral coupling acts within each helicity sector and is diagonal in the axial spin basis. The corresponding contributions to the Heisenberg equations for canonical OAM and SAM are
\begin{equation}
\left.\dot{\hat L}_z^{\mathrm{can}}\right|_\kappa^{(a)}=k_z(\partial_\phi\kappa_{\mathrm{eff}})\hat S_z^{(a)},\qquad \left.\dot{\hat S}_z^{(a)}\right|_\kappa=0.
\label{eq:mat_chiral_SO}
\end{equation}
The effective chirality parameter transforms under material rotation as $\kappa_{\mathrm{eff},\Theta}(r,\phi,z)=\kappa_{\mathrm{eff},0}(r,\phi-\Theta,z)$, yielding $\partial_\Theta\kappa_{\mathrm{eff}}=-\partial_\phi\kappa_{\mathrm{eff}}$. The chiral contribution to TAM evolution in each helicity sector thus satisfies
\begin{equation}
\left.\dot{\hat J}_z^{(a)}\right|_\kappa=\mathrm i[\delta\hat H_\kappa^{(a)},\hat J_z^{(a)}]=k_z(\partial_\phi\kappa_{\mathrm{eff}})\hat S_z^{(a)}=\partial_\Theta\delta\hat H_\kappa^{(a)}.
\label{eq:mat_chiral_J}
\end{equation}
In this transverse approximation, AM exchange is governed by the azimuthal gradient of the effective chirality parameter and occurs entirely through canonical OAM.
\subsection{Omega-type magnetoelectric coupling.}
We next consider reciprocal omega-type magnetoelectric coupling~\cite{Asadchy2018Bianisotropic}, characterized by the antisymmetric tensor
\begin{equation}
\boldsymbol\xi=\boldsymbol\zeta=\begin{pmatrix}0&\mathrm i\xi&0\\-\mathrm i\xi&0&0\\0&0&0\end{pmatrix},
\label{eq:mat_omega_cartesian}
\end{equation}
where $\xi=\xi(\mathbf r)$ is real. In the circular polarization basis, this tensor takes the form
\begin{equation}
\boldsymbol\xi=\boldsymbol\zeta=\xi\operatorname{diag}(-1,1,0).
\label{eq:mat_omega_helicity}
\end{equation}
The inverse magnetoelectric tensor is $M=\xi_{\mathrm{eff}}\operatorname{diag}(-1,1,0)$, where $\xi_{\mathrm{eff}}=g_Dg_B\xi$. Its purely transverse structure gives $\hat{\mathsf X}=-\xi_{\mathrm{eff}}\sigma_3$, $\hat{\mathsf A}=0$, and $\hat{\mathsf B}=2\xi_{\mathrm{eff}}I_2$. Equation~\eqref{eq:mat_ME_H4} then yields
\begin{equation}
\delta\hat H_{\mathrm{om}}=\mathrm i k_z\xi_{\mathrm{eff}}\begin{pmatrix}0_2&\sigma_1\\\sigma_1&0_2\end{pmatrix},
\label{eq:mat_omega_H_reordered}
\end{equation}
which represents a direct $\gamma^5$ coupling between the two helicity sectors, distinct from the constitutive-mismatch contribution $\hat H_{\gamma^5}$.

Since $[\delta\hat H_{\mathrm{om}},\hat\Sigma_z]=0$,
the omega-type contributions to the SAM and canonical
OAM evolution are
\begin{equation}
\left.\dot{\hat\Sigma}_z\right|_{\mathrm{om}}=0,\qquad
\left.\dot{\hat L}_z^{\mathrm{can}}\right|_{\mathrm{om}}
=-\partial_\phi\delta\hat H_{\mathrm{om}}.
\label{eq:mat_omega_SO}
\end{equation}
Under axial rotations, the tensor structure remains
invariant, while its effective amplitude transforms as
$\xi_{\mathrm{eff},\Theta}(r,\phi,z)
=\xi_{\mathrm{eff},0}(r,\phi-\Theta,z)$.
The resulting TAM evolution satisfies
\begin{equation}
\left.\dot{\hat J}_z\right|_{\mathrm{om}}
=\mathrm i[\delta\hat H_{\mathrm{om}},\hat J_z]
=\partial_\Theta\delta\hat H_{\mathrm{om}}.
\label{eq:mat_omega_J}
\end{equation}
Azimuthal variations of $\xi_{\mathrm{eff}}$ thus mediate
AM exchange between light and matter solely through
canonical OAM at this order.

\begin{figure}[!htbp]
\centering
\includegraphics[width=0.9\textwidth]{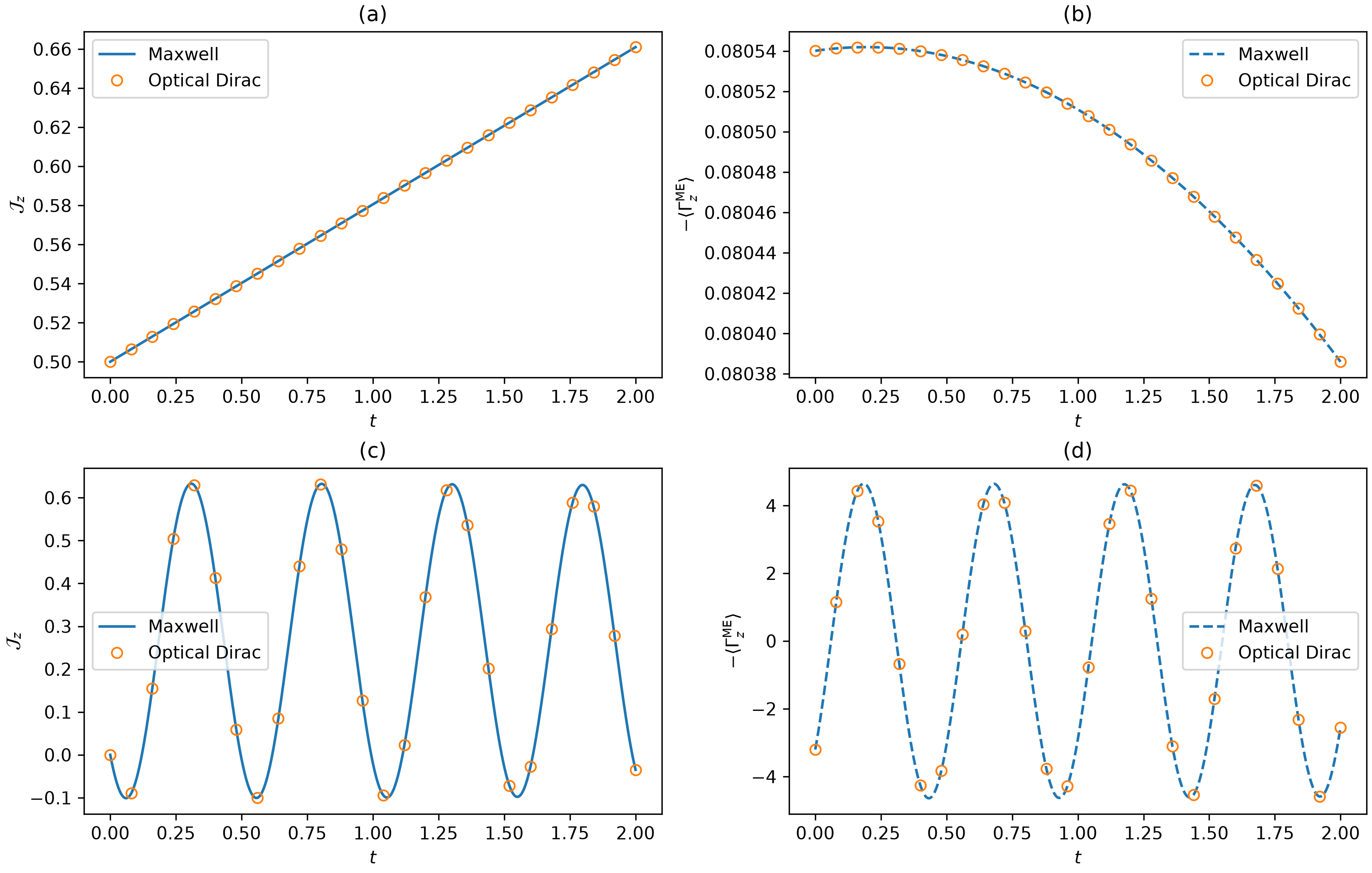}
\caption{Magnetoelectric AM exchange for chiral (a,b) and omega-type (c,d) couplings. (a,c) Optical TAM. (b,d) Negative magnetoelectric reaction torque.}
\label{fig:ME_AM_torque}
\end{figure}

Figure~\ref{fig:ME_AM_torque} compares the TAM evolution
and magnetoelectric reaction torque obtained from
independent Maxwell and optical Dirac calculations for
$g_D=g_B=1$.
For chiral coupling, the nearly linear increase in TAM
is consistent with the approximately constant
$-\langle\Gamma_z^{\mathrm{ME}}\rangle$
[Fig.~\ref{fig:ME_AM_torque}(a,b)].
In contrast, omega-type coupling produces oscillations
in both TAM and reaction torque for a mixed-frequency
complex-field initial state
[Fig.~\ref{fig:ME_AM_torque}(c,d)].
Both responses satisfy the magnetoelectric AM balance
in Eq.~\eqref{eq:mat_ME_reaction_partial}.

The oscillatory response of the omega-type interaction
can be understood in terms of coherence between the
positive- and negative-frequency branches.
For the unit background, the anticommutation relation
$\{\delta\hat H_{\mathrm{om}},\beta\}=0$ reveals the
coupling between opposite-frequency components of the
reference Hamiltonian $k_z\beta$.
Writing $\Psi=(u_1,v_1,u_2,v_2)^T$, we obtain the
corresponding TAM rate,
\begin{equation}
\left.\dot{\mathcal J}_z\right|_{\mathrm{om}}
=\frac14\int_V(\partial_\phi\xi_{\mathrm{eff}})
\operatorname{Im}\!\left(u_1^*v_2+u_2^*v_1\right)
\mathrm d^3r.
\label{eq:mat_omega_interbranch_AM}
\end{equation}
The interference terms in this expression connect the
AM exchange with the relative phases of the coupled
frequency components. For a coherent superposition
of modes with signed eigenfrequencies $\omega_+>0>\omega_-$,
the interbranch contribution oscillates at
$\Omega_{\mathrm{osc}}=\omega_+-\omega_-\simeq2\omega$
in the nearly symmetric spectrum.
This coherence mechanism is analogous to that underlying
optical ZB~\cite{longhi2010zb,dreisow2010zb,yang2026bogoliubovdynamicszitterbewegungoptical},
giving rise to the ZB-like TAM and torque oscillations
observed in Fig.~\ref{fig:ME_AM_torque}(c,d).
\subsection{Unified Hamiltonian and AM balance.}
The optical Dirac Hamiltonian depends linearly on the inverse
constitutive matrix. To first order in the magnetoelectric
coupling, it decomposes as
\begin{equation}
\hat H=\underbrace{\hat H_{\mathrm d}+\hat H_{Q_1}
+\hat H_{Q_2}}_{\hat H_{\mathrm{sd}}}
+\hat H_{\gamma^5}
+\underbrace{\delta\hat H_\kappa
+\delta\hat H_{\mathrm{om}}}_{\delta\hat H_{\mathrm{ME}}}.
\label{eq:mat_unified_H}
\end{equation}
The scalar, rank-1, and rank-2 components of the average inverse
constitutive tensor $\overline\Gamma$ generate the spin-degenerate
part $\hat H_{\mathrm{sd}}$.
The electric--magnetic mismatch $\delta\Gamma$ gives rise to
$\hat H_{\gamma^5}$, while $\delta\hat H_{\mathrm{ME}}$ combines
the reciprocal chiral and omega-type responses.

Each of the six terms $\hat H_\nu$ in Eq.~\eqref{eq:mat_unified_H}, with
$\nu=\mathrm d,Q_1,Q_2,\gamma^5,\kappa,\mathrm{om}$, satisfies
the rotational covariance relation
$\mathrm i[\hat H_\nu,\hat J_z]=\partial_\Theta\hat H_\nu$.
Combining the Heisenberg equation for $\hat J_z$ with the
Maxwell virtual-work relation then extends the AM balance
for the rank-1 and rank-2 terms
\ifcsname r@eq:mat_Q_reaction\endcsname
[Eq.~\eqref{eq:mat_Q_reaction}]
\fi
to the full Hamiltonian. For vanishing boundary terms, we obtain
\begin{equation}
\frac{\mathrm d\mathcal J_z}{\mathrm dt}
=\frac{1}{8k_z}\int_V
\Psi^\dagger\beta(\partial_\Theta\hat H)\Psi\,\mathrm d^3r
=-\sum_\nu\langle\Gamma_z^\nu\rangle
=-\langle\Gamma_z^{\mathrm{mat}}\rangle.
\label{eq:mat_ME_reaction}
\end{equation}
\begin{table*}[!htbp]
\centering
\caption{Selection rules and axial symmetry in the optical Dirac Hamiltonian.}
\label{tab:mat_constitutive_channels}
\begingroup
\ifdim\textwidth<470pt\footnotesize\else\small\fi
\setlength{\tabcolsep}{2.5pt}
\renewcommand{\arraystretch}{1.36}
\newcommand{\AMfilled}{\rule{.48em}{.48em}}
\newcommand{\AMopen}{\fbox{\rule{0pt}{.40em}\rule{.40em}{0pt}}}
\newcommand{\AMblocks}[2]{%
  \begingroup
  \setlength{\fboxsep}{0pt}\setlength{\fboxrule}{.04em}%
  $\vcenter{\offinterlineskip
    \hbox{#1\kern.1em#2}\kern.1em
    \hbox{#2\kern.1em#1}}$%
  \endgroup\hspace{.55em}}
\newcommand{\AMintra}{\AMblocks{\AMfilled}{\AMopen}Intrablock}
\newcommand{\AMinter}{\AMblocks{\AMopen}{\AMfilled}\textbf{Interblock}}
\begin{tabular*}{\textwidth}{@{\extracolsep{\fill}}lclccc@{}}
\hline\hline
Response & Operator & Helicity coupling & $\Delta s_z$ &
Spin-flip element & Axial symmetry \\
\hline
Scalar ($Q_0,q_0$) & $\hat H_{\mathrm d}$ & \AMintra &
$0,\pm2$ & $\hat k_+q_0\hat k_+/k_z$ &
$\partial_\phi Q_0=\partial_\phi q_0=0$ \\
Rank 1 ($Q_{\pm1}$) & $\hat H_{Q_1}$ & \AMintra &
$0,\pm2$ & $-\{Q_{+1},\hat k_+\}$ &
$(\partial_\phi\pm\mathrm i)Q_{\pm1}=0$ \\
Rank 2 ($Q_{\pm2}$) & $\hat H_{Q_2}$ & \AMintra &
$\pm2$ & $k_z Q_{+2}$ &
$(\partial_\phi\pm2\mathrm i)Q_{\pm2}=0$ \\
Mismatch ($\delta\Gamma$) & $\hat H_{\gamma^5}$ & \AMinter &
$0,\pm2$ & $\delta\hat p_+$ &
$\partial_\Theta(\delta\Gamma_\Theta)=0$ \\
\hline
Reciprocal chiral & $\delta\hat H_\kappa$ & \AMintra &
$0$ & $0$ & $\partial_\phi\kappa_{\mathrm{eff}}=0$ \\
Omega-type & $\delta\hat H_{\mathrm{om}}$ & \AMinter &
$0$ & $0$ & $\partial_\phi\xi_{\mathrm{eff}}=0$ \\
\hline\hline
\end{tabular*}
\endgroup
\end{table*}
For each constitutive term in $\hat H$,
Table~\ref{tab:mat_constitutive_channels} lists the helicity
and axial spin selection rules and the axial symmetry condition.
Filled squares indicate which $2\times2$ blocks of each
operator can be nonzero.
The allowed changes $\Delta s_z$ refer to individual matrix elements.
The spin-flip column gives the matrix element for $v_1\to u_1$
within a helicity sector (\textit{intrablock}) or for $u_2\to u_1$
between opposite helicity sectors (\textit{interblock}).

Each condition in the last column implies
$\partial_\Theta\hat H_\nu=0$, so Eq.~\eqref{eq:mat_ME_reaction}
gives $\langle\Gamma_z^\nu\rangle=0$ for every optical state.
The rank-1 and rank-2 terms can still flip the axial spin at
fixed helicity, with a compensating change in canonical OAM
given by $\Delta\ell=-\Delta s_z=\pm2$. The mismatch term $\hat H_{\gamma^5}$ couples opposite helicities
through both spin-preserving and spin-flip matrix elements,
whereas the omega-type term couples them only at fixed $s_z$.
The chiral and omega-type terms both commute with $\hat\Sigma_z$, so any
axial reaction torque due to azimuthal variations of
$\kappa_{\mathrm{eff}}$ or $\xi_{\mathrm{eff}}$ arises solely
through canonical OAM.

\section{Conclusion}
\label{sec:conclusion}

The AM balance derived from the four-component optical Dirac
Hamiltonian distinguishes SAM--OAM conversion at fixed optical TAM
from AM transfer to the medium. Rotational covariance of the
Hamiltonian and the Maxwell virtual-work principle yield the same
mechanical reaction torque.

In spin-degenerate media, rank-1 and rank-2 constitutive couplings
mediate SAM--OAM conversion through distinct mechanisms subject to
the same selection rule under axial rotational symmetry.
Electric--magnetic constitutive mismatch couples the helicity sectors
through $\gamma^5$-dependent terms, whereas reciprocal chiral
coupling leaves them decoupled. With omega-type magnetoelectric
coupling, coherence between positive- and negative-frequency branches
induces ZB-like oscillations of optical TAM and mechanical torque.

In the PTFE rod, a $\pi$ phase shift applied to the
$\mathrm{HE}_{11}$ mode alone increases the number of SAM--OAM
exchange reversals from three to five within the same observation
window. This coherent control relies on interference among three
positive-frequency guided modes and leaves the modal weights and
optical TAM unchanged. A continuous phase sweep reveals that the two
additional reversals appear or disappear together. Simulations of the
proposed microwave experiment predict opposite signs of the spin
contrast outside the rod for the two phase settings.

The phase of a single guided mode thus controls whether an additional
interval of reversed SAM--OAM exchange occurs and how long it lasts.
The presence or absence of this interval could encode a bit in the
temporal evolution of the optical spin at fixed modal powers. Near
threshold, the time between the two reversals grows as the square
root of the phase detuning. Measuring this separation could thus
reveal relative phase shifts even in the presence of a common timing
offset.

\appendix

\section[Maxwell virtual work and four-component Hamiltonian]{Maxwell virtual work and normalization of the six-to-four-component Hamiltonian}
\label{app:maxwell_six_to_four}
We consider the rigid rotation of the material about the longitudinal $z$ axis, as described in Sec.~\ref{sec:material_torque_h}.
The Maxwell virtual-work torque is expressed in the
four-component optical-Dirac representation,
establishing the normalization of the reduced
Hamiltonian and its relation to the electromagnetic energy.
We use natural units $c=\hbar=\varepsilon_0=\mu_0=1$
and the monochromatic convention
$\mathrm{e}^{-\mathrm{i}\omega t}$.
The medium is assumed to be linear, lossless,
nondispersive, and free of magnetoelectric coupling,
with real, symmetric, and positive-definite
constitutive tensors in the Cartesian basis.
The variable $\Theta$ denotes the physical rotation
angle of the material about the $z$ axis,
whereas $t$ denotes physical time.

\subsection{Electric and magnetic constitutive responses}
We first consider a stationary medium with purely electric and magnetic constitutive responses, $\mathbf D=\boldsymbol\varepsilon\mathbf E$ and $\mathbf B=\boldsymbol\mu\mathbf H$. In the absence of free charges and currents, Maxwell's equations are
\begin{equation}
\partial_t\mathbf D=\nabla\times\mathbf H,\qquad
\partial_t\mathbf B=-\nabla\times\mathbf E,\qquad
\nabla\cdot\mathbf D=\nabla\cdot\mathbf B=0.
\label{eq:app_vw_maxwell}
\end{equation}
These equations yield Poynting's energy conservation law,
\begin{equation}
\partial_t u_{\mathrm{EM}}+\nabla\cdot\mathbf S=0,\qquad
u_{\mathrm{EM}}=\frac12(\mathbf E\cdot\mathbf D+\mathbf H\cdot\mathbf B),\quad
\mathbf S=\mathbf E\times\mathbf H.
\label{eq:app_vw_poynting}
\end{equation}
For the spin-degenerate medium, $\boldsymbol\varepsilon=\boldsymbol\mu=\chi$,
we define the inverse constitutive tensor $\Gamma=\chi^{-1}$.
The six-component electromagnetic flux field and the
corresponding inverse constitutive matrix are
\begin{equation}
 \mathcal F=\begin{pmatrix}\mathbf D\\\mathbf B\end{pmatrix},\qquad
 \mathcal C=
 \begin{pmatrix}\Gamma&0\\0&\Gamma\end{pmatrix}.
 \label{eq:app6_FM}
\end{equation}
For monochromatic complex amplitudes, the cycle-averaged electromagnetic energy is
\begin{equation}
 \mathcal E_{\mathrm{EM}}=\frac14\int_V\mathcal F^\dagger\mathcal C\mathcal F\,\mathrm{d}^3r,
 \label{eq:app6_energy6}
\end{equation}
where the factor $1/4$ follows from the quadratic electromagnetic energy and the cycle average of monochromatic fields.
To express this energy in the optical Dirac representation, we use the transverse fields $\mathbf D_\perp$ and $\mathbf B_\perp$ in the circular polarization basis. The four-component wave function in the original basis is
\begin{equation}
 \widetilde\Psi=\begin{pmatrix}\widetilde\Psi_+\\\widetilde\Psi_-\end{pmatrix},\qquad
 \widetilde\Psi_\pm=\mathbf D_\perp\pm\mathrm{i}\sigma_3\mathbf B_\perp,
 \qquad \sigma_3=\operatorname{diag}(1,-1).
 \label{eq:app6_spinor}
\end{equation}
Its definition gives $\mathbf D_\perp=(\widetilde\Psi_++\widetilde\Psi_-)/2$ and $\mathbf B_\perp=-\mathrm{i}\sigma_3(\widetilde\Psi_+-\widetilde\Psi_-)/2$. In a fixed longitudinal wave-number sector with $k_z>0$, the Maxwell constraints $\nabla\cdot\mathbf D=\nabla\cdot\mathbf B=0$ determine the longitudinal components. We introduce
\begin{equation}
 \hat k_\pm=\frac{\hat k_x\mp\mathrm{i}\hat k_y}{\sqrt2},\quad
 \hat{\Lambda}=\frac1{k_z}\begin{pmatrix}\hat k_-&\hat k_+\end{pmatrix},\quad
 \hat P=\begin{pmatrix}I_2\\-\hat{\Lambda}\end{pmatrix},
 \label{eq:app6_P}
\end{equation}
so that $\mathbf D=\hat P\mathbf D_\perp$ and $\mathbf B=\hat P\mathbf B_\perp$. The six-component flux field can therefore be reconstructed as
\begin{equation}
 \mathcal F=\hat{\mathcal V}\widetilde\Psi,\qquad
 \hat{\mathcal V}=\frac12\begin{pmatrix}
 \hat P&\hat P\\-\mathrm{i}\hat P\sigma_3&\mathrm{i}\hat P\sigma_3
 \end{pmatrix}.
 \label{eq:app6_U}
\end{equation}
Substitution into Eq.~\eqref{eq:app6_energy6} yields the four-component energy matrix and its quadratic form,
\begin{equation}
 \hat{\mathcal G}=\hat{\mathcal V}^\dagger\mathcal C\hat{\mathcal V},\qquad
 \mathcal E_{\mathrm{EM}}=\frac14\int_V\widetilde\Psi^\dagger\hat{\mathcal G}\widetilde\Psi\,\mathrm{d}^3r,
 \label{eq:app6_G}
\end{equation}
where $\hat{\mathcal V}^\dagger$ includes the adjoints of the transverse differential operators under the appropriate boundary conditions. In the circular polarization basis, the inverse constitutive tensor takes the form of Eq.~\eqref{eq:single_constitutive},
\begin{equation}
 \Gamma=\begin{pmatrix}
 Q_{0}&Q_{+2}&Q_{+1}\\
 Q_{-2}&Q_{0}&Q_{-1}\\
 Q_{-1}&Q_{+1}&q_{0}
 \end{pmatrix},\qquad
 Q_{-n}=Q_{+n}^*.
 \label{eq:app6_Q}
\end{equation}
Its projection onto the transverse components is
\begin{equation}
 \hat A=\hat P^\dagger\Gamma \hat P
 =\begin{pmatrix}
 \hat a_{11}&\hat a_{12}\\
 \hat a_{21}&\hat a_{22}
 \end{pmatrix},
 \qquad \hat a_{21}=\hat a_{12}^\dagger.
 \label{eq:app6_A}
\end{equation}
Equations~\eqref{eq:app6_P} and \eqref{eq:app6_Q} give
\begin{align}
 \hat a_{11}={}&Q_{0}
 -\frac{Q_{+1}\hat k_-+\hat k_+Q_{-1}}{k_z}
 +\frac{\hat k_+q_{0}\hat k_-}{k_z^2},\notag\\
 \hat a_{22}={}&Q_{0}
 -\frac{Q_{-1}\hat k_++\hat k_-Q_{+1}}{k_z}
 +\frac{\hat k_-q_{0}\hat k_+}{k_z^2},\notag\\
 \hat a_{12}={}&Q_{+2}
 -\frac{Q_{+1}\hat k_++\hat k_+Q_{+1}}{k_z}
 +\frac{\hat k_+q_{0}\hat k_+}{k_z^2},
 \qquad \hat a_{21}=\hat a_{12}^\dagger.
 \label{eq:app6_aij}
\end{align}
These matrix elements retain the longitudinal-field contributions and the ordering of the constitutive coefficients and momentum operators. Equation~\eqref{eq:app6_G} then becomes
\begin{equation}
 \hat{\mathcal G}=\frac14\begin{pmatrix}
 \hat A+\sigma_3\hat A\sigma_3&
 \hat A-\sigma_3\hat A\sigma_3\\
 \hat A-\sigma_3\hat A\sigma_3&
 \hat A+\sigma_3\hat A\sigma_3
 \end{pmatrix}
 =\frac12\begin{pmatrix}
 \hat a_{11}&0&0&\hat a_{12}\\
 0&\hat a_{22}&\hat a_{21}&0\\
 0&\hat a_{12}&\hat a_{11}&0\\
 \hat a_{21}&0&0&\hat a_{22}
 \end{pmatrix}.
 \label{eq:app6_Gmatrix}
\end{equation}
Since $\Gamma$ is Hermitian and positive definite, $\hat{\mathcal G}$ is Hermitian and positive on the physical subspace. Comparison of Eq.~\eqref{eq:app6_Gmatrix} with the optical Dirac Hamiltonian in the original basis, defined by $\mathrm i\partial_t\widetilde\Psi=\hat{\mathcal H}\widetilde\Psi$~\cite{PhysRevA.106.043513,yangfeng2025}, gives $\hat{\mathcal G}=(2k_z)^{-1}\widetilde\beta\hat{\mathcal H}$, where $\widetilde\beta=\operatorname{diag}(I_2,-I_2)$. This relation holds within the fixed-$k_z$ reduction (or the corresponding longitudinal-carrier approximation). Hermiticity of $\hat{\mathcal G}$ implies $\hat{\mathcal H}^\dagger\widetilde\beta=\widetilde\beta\hat{\mathcal H}$. Consequently, Eq.~\eqref{eq:app6_G} can be expressed as
\begin{equation}
\mathcal E_{\mathrm{EM}}
=\frac1{8k_z}\int_V
\widetilde\Psi^\dagger\widetilde\beta
\hat{\mathcal H}\widetilde\Psi\,\mathrm d^3r.
\label{eq:app6_energyH}
\end{equation}
We now introduce a rigid rotation of the material about the $z$ axis through an angle $\Theta$. The constitutive tensors in the fixed laboratory frame transform as
\begin{equation}
\boldsymbol\varepsilon_\Theta(\mathbf r)
=R_z(\Theta)\boldsymbol\varepsilon_0\bigl(R_z^{-1}(\Theta)\mathbf r\bigr)R_z^T(\Theta),\qquad
\boldsymbol\mu_\Theta(\mathbf r)
=R_z(\Theta)\boldsymbol\mu_0\bigl(R_z^{-1}(\Theta)\mathbf r\bigr)R_z^T(\Theta).
\end{equation}
Here $R_z(\Theta)$ is the three-dimensional rotation matrix, and the subscript $0$ denotes the unrotated material. This transformation incorporates the rotation of both the constitutive axes and the spatial distribution, including material interfaces. For the spin-degenerate medium, inversion of the rotated tensor gives
\begin{equation}
\label{zhuandong}
\Gamma_\Theta(\mathbf r)=R_z(\Theta)\Gamma_0\bigl(R_z^{-1}(\Theta)\mathbf r\bigr)R_z^T(\Theta).
\end{equation}
In the circular polarization basis, the components of Eq.~\eqref{eq:app6_Q} transform according to Eq.~\eqref{eq:mat_Q_rotation}, namely $Q_{\pm n,\Theta}(r,\phi)=\mathrm e^{\mp\mathrm i n\Theta}Q_{\pm n,0}(r,\phi-\Theta)$ for $n=1,2$. The scalar components satisfy $Q_{0,\Theta}(r,\phi)=Q_{0,0}(r,\phi-\Theta)$ and $q_{0,\Theta}(r,\phi)=q_{0,0}(r,\phi-\Theta)$.
At each fixed $\Theta$, the material is stationary and the preceding energy reduction applies with $\Gamma$ replaced by $\Gamma_\Theta$. Thus,
\begin{equation*}
\hat{\mathcal G}_\Theta=\hat{\mathcal V}^\dagger\mathcal C_\Theta\hat{\mathcal V}=\frac{1}{2k_z}\widetilde\beta\hat{\mathcal H}_\Theta,\qquad
\mathcal C_\Theta=\operatorname{diag}(\Gamma_\Theta,\Gamma_\Theta).
\end{equation*}
The reconstruction operator $\hat{\mathcal V}$ depends only on the fixed laboratory basis and the differential operators at a given $k_z$, so $\partial_\Theta\hat{\mathcal V}=0$. Differentiation with respect to the rotation angle gives
\begin{equation}
 \partial_\Theta \hat{\mathcal G}_\Theta =\frac1{2k_z}\widetilde\beta\partial_\Theta \hat{\mathcal H}_\Theta.
 \label{eq:app6_dG}
\end{equation}

Consider an infinitesimal virtual rotation of the material,
$\Theta\rightarrow\Theta+\delta\Theta$, with the electromagnetic
field variables $\mathbf D$ and $\mathbf B$ held fixed.
For independent electric and magnetic responses, the
instantaneous electromagnetic energy is
\begin{equation}
H_{\mathrm{EM}}[\mathbf D,\mathbf B;\Theta]
=\frac12\int_V\!\left[
\mathbf D\cdot\boldsymbol\varepsilon_\Theta^{-1}\mathbf D
+\mathbf B\cdot\boldsymbol\mu_\Theta^{-1}\mathbf B
\right]\mathrm{d}^3r.
\label{eq:app_vw_energy}
\end{equation}
According to the Maxwell virtual-work principle, the
variation of the electromagnetic energy under an
infinitesimal material rotation satisfies
$\delta H_{\mathrm{EM}}=-\Gamma_z^{\mathrm{mat}}\delta\Theta$.
For monochromatic fields, the cycle-averaged mechanical
reaction torque is therefore
\begin{equation}
\left\langle\Gamma_z^{\mathrm{mat}}\right\rangle
=-\frac14\int_V\!\Big[
\mathbf D^*\cdot(\partial_\Theta\boldsymbol\varepsilon_\Theta^{-1})\mathbf D
+\mathbf B^*\cdot(\partial_\Theta\boldsymbol\mu_\Theta^{-1})\mathbf B
\Big]\mathrm{d}^3r.
\label{eq:app_vw_torque_average}
\end{equation}
Throughout the virtual rotation, the integration region $V$
remains fixed in the laboratory frame, with the rotation
of the material texture and its interfaces incorporated
through the $\Theta$ dependence of the constitutive tensors.

For spin-degenerate media, Eqs.~\eqref{eq:app6_G},
\eqref{eq:app6_energyH}, and \eqref{eq:app6_dG} allow us
to express the Maxwell virtual-work torque in terms of
the rotational derivative of the optical Dirac Hamiltonian
at fixed $\widetilde\Psi$. Rotational covariance gives
$\partial_\Theta\hat{\mathcal H}_\Theta
=\mathrm i[\hat{\mathcal H}_\Theta,\hat{\mathcal J}_z]
=\mathrm d\hat{\mathcal J}_z/\mathrm dt$.
For vanishing boundary AM flux, Eq.~\eqref{eq:app_vw_torque_average}
then becomes
\begin{equation}
\big\langle\Gamma_z^{\mathrm{mat}}\big\rangle
=-\frac{1}{8k_z}\int_V\widetilde\Psi^\dagger\widetilde\beta
(\partial_\Theta\hat{\mathcal H}_\Theta)\widetilde\Psi\,\mathrm d^3r
=-\frac{\mathrm d\mathcal J_z}{\mathrm dt}.
\label{eq:app6_torqueH}
\end{equation}
This relation thus establishes the equivalence between the mechanical reaction torque derived from Maxwell virtual work and the loss rate of optical TAM.

\subsection{Extension to general magnetoelectric media}
The preceding formulation can be extended to magnetoelectric media by allowing cross couplings between the electric and magnetic fields in addition to independent electric and magnetic constitutive tensors~\cite{Kim2020Topological,MackayLakhtakia2010}:
\begin{equation*}
\begin{pmatrix}\mathbf D\\\mathbf B\end{pmatrix}
=\begin{pmatrix}\boldsymbol\varepsilon&\boldsymbol\xi\\\boldsymbol\zeta&\boldsymbol\mu\end{pmatrix}
\begin{pmatrix}\mathbf E\\\mathbf H\end{pmatrix},
\end{equation*}
where $\boldsymbol\xi$ and $\boldsymbol\zeta$ describe the magnetoelectric response and satisfy $\boldsymbol\zeta=\boldsymbol\xi^\dagger$ in the lossless, nondispersive model considered here. To first order in the magnetoelectric coupling, the inverse constitutive relations become
\begin{equation}
\begin{aligned}
\mathbf E&\simeq\boldsymbol\varepsilon^{-1}\mathbf D-\boldsymbol\varepsilon^{-1}\boldsymbol\xi\boldsymbol\mu^{-1}\mathbf B,\\
\mathbf H&\simeq\boldsymbol\mu^{-1}\mathbf B-\boldsymbol\mu^{-1}\boldsymbol\zeta\boldsymbol\varepsilon^{-1}\mathbf D.
\end{aligned}
\label{eq:app6_ME_inverse}
\end{equation}
This expansion isolates the magnetoelectric correction to the inverse constitutive matrix from the average and mismatch contributions defined in Eq.~\eqref{eq:gen_gamma5_delta_Gamma},
\begin{equation}
\mathcal M=\begin{pmatrix}\boldsymbol\varepsilon^{-1}&-M\\-M^\dagger&\boldsymbol\mu^{-1}\end{pmatrix}
=\begin{pmatrix}\overline\Gamma+\delta\Gamma&0\\0&\overline\Gamma-\delta\Gamma\end{pmatrix}
+\underbrace{\begin{pmatrix}0&-M\\-M^\dagger&0\end{pmatrix}}_{\delta\mathcal M_{\mathrm{ME}}},
\label{eq:app6_ME_constitutive}
\end{equation}
where $M=\boldsymbol\varepsilon^{-1}\boldsymbol\xi\boldsymbol\mu^{-1}$.
Because the field reconstruction in Eq.~\eqref{eq:app6_U} is independent of the constitutive response, the same projection gives the magnetoelectric energy matrix $\delta\hat{\mathcal G}_{\mathrm{ME}}=\hat{\mathcal V}^\dagger\delta\mathcal M_{\mathrm{ME}}\hat{\mathcal V}$ [Eq.~\eqref{eq:app6_G}]. Its contribution to the Hamiltonian follows directly from Eq.~\eqref{eq:app6_energyH},
\begin{equation}
\delta\hat{\mathcal H}_{\mathrm{ME}}=2k_z\widetilde\beta\delta\hat{\mathcal G}_{\mathrm{ME}}.
\label{eq:app6_general_projection}
\end{equation}
Through the basis transformation in Eq.~\eqref{eq:mat_J_reorder}, the correction $\delta\hat H_{\mathrm{ME}}=T\delta\hat{\mathcal H}_{\mathrm{ME}}T^{-1}$ enters the optical Dirac equation as
\begin{equation}
\mathrm i\partial_t\Psi=
(\hat H_{\mathrm{sd}}+\hat H_{\gamma^5}
+\delta\hat H_{\mathrm{ME}})\Psi,
\label{eq:app6_ME_H_total}
\end{equation}
where $\hat H_{\mathrm{sd}}+\hat H_{\gamma^5}$ is given by Eq.~\eqref{eq:gen_gamma5_coupling_blocks}. The explicit matrix structure of the additional coupling is
\begin{equation}
\delta\hat H_{\mathrm{ME}}=\frac{\mathrm i k_z}{2}
\begin{pmatrix}
\hat{\mathsf A}_{11}&\hat{\mathsf B}_{12}&\hat{\mathsf A}_{12}&\hat{\mathsf B}_{11}\\
\hat{\mathsf B}_{21}&\hat{\mathsf A}_{22}&\hat{\mathsf B}_{22}&\hat{\mathsf A}_{21}\\
\hat{\mathsf A}_{21}&\hat{\mathsf B}_{22}&\hat{\mathsf A}_{22}&\hat{\mathsf B}_{21}\\
\hat{\mathsf B}_{11}&\hat{\mathsf A}_{12}&\hat{\mathsf B}_{12}&\hat{\mathsf A}_{11}
\end{pmatrix},
\label{eq:app6_ME_H}
\end{equation}
with $\hat{\mathsf A}_{ij}$ and $\hat{\mathsf B}_{ij}$ denoting the matrix elements of
\begin{equation}
\hat{\mathsf A}=\hat{\mathsf X}\sigma_3-\sigma_3\hat{\mathsf X}^\dagger,\qquad
\hat{\mathsf B}=-\hat{\mathsf X}\sigma_3-\sigma_3\hat{\mathsf X}^\dagger,\qquad
\hat{\mathsf X}=\hat P^\dagger M\hat P,
\label{eq:app6_ME_AB}
\end{equation}
where the relations $\hat{\mathsf A}^\dagger=-\hat{\mathsf A}$ and
$\hat{\mathsf B}^\dagger=\hat{\mathsf B}$ ensure that
$\delta\hat H_{\mathrm{ME}}^\dagger\beta
=\beta\delta\hat H_{\mathrm{ME}}$.
Since the Hamiltonian correction is derived from the electromagnetic energy matrix, the cycle-averaged magnetoelectric energy admits equivalent expressions in terms of the Maxwell fields and the optical wave function,
\begin{equation}
\delta\mathcal E_{\mathrm{EM}}
=-\frac12\operatorname{Re}\int_V\mathbf D^\dagger M\mathbf B\,\mathrm d^3r
=\frac1{8k_z}\int_V\Psi^\dagger\beta\delta\hat H_{\mathrm{ME}}\Psi\,\mathrm d^3r.
\label{eq:app6_ME_energy}
\end{equation}
For a rigid rotation of the medium about the $z$ axis by an angle $\Theta$, Eq.~\eqref{zhuandong} determines $M_\Theta$ and hence the rotated Hamiltonian correction $\delta\hat H_{\mathrm{ME},\Theta}$ through Eq.~\eqref{eq:app6_ME_AB}. Applying the virtual-work relation to Eq.~\eqref{eq:app6_ME_energy} gives the magnetoelectric reaction torque,
\begin{equation}
\langle\Gamma_z^{\mathrm{ME}}\rangle
=\frac12\operatorname{Re}\int_V\mathbf D^\dagger(\partial_\Theta M_\Theta)\mathbf B\,\mathrm d^3r
=-\frac1{8k_z}\int_V\Psi^\dagger\beta(\partial_\Theta\delta\hat H_{\mathrm{ME},\Theta})\Psi\,\mathrm d^3r.
\label{eq:app6_ME_torque}
\end{equation}
For the magnetoelectric correction, rotational covariance [Eq.~\eqref{eq:mat_rotation_covariance}] gives $\partial_\Theta\delta\hat H_{\mathrm{ME},\Theta}=\mathrm i[\delta\hat H_{\mathrm{ME},\Theta},\hat J_z]$. Inserting this commutator into Eq.~\eqref{eq:app6_ME_torque} establishes the balance between the magnetoelectric torque and the corresponding optical TAM rate in the absence of boundary terms,
\begin{equation}
\dot{\mathcal J}^{\mathrm{ME}}_z=-\langle\Gamma_z^{\mathrm{ME}}\rangle.
\label{eq:mat_ME_reaction_partial}
\end{equation}

\bibliography{main}
\end{document}